\documentclass[lettersize,journal]{IEEEtran}
\usepackage{amsmath,amsfonts}
\usepackage{amsthm}
\usepackage{array}
\usepackage[caption=false,font=normalsize,labelfont=sf,textfont=sf]{subfig}
\usepackage{textcomp}
\usepackage{stfloats}
\usepackage{url}
\usepackage{verbatim}
\usepackage{graphicx}
\usepackage{cite}
\usepackage{amssymb}
\usepackage{xcolor}

\usepackage{enumitem}
\usepackage{booktabs}
\usepackage[table]{xcolor}
\usepackage[linesnumbered,ruled]{algorithm2e}

\usepackage{tikz}
\usetikzlibrary{calc,shapes,arrows}
\usepackage{xspace}
\usepackage{overpic}
\usepackage[many]{tcolorbox}
\tcbuselibrary{skins}
\newtcolorbox{resp1}[1][]{
	enhanced jigsaw,
	colback=gray!5!white,
	colframe=gray!80!black,
	size=small,
	boxrule=1pt,
	halign title=flush center,
	coltitle=black,
	breakable,
	drop shadow=black!50!white,
	attach boxed title to top left={xshift=1cm,yshift=-\tcboxedtitleheight/2,yshifttext=-\tcboxedtitleheight/2},
	minipage boxed title=3cm,
	boxed title style={
		colback=white,
		size=fbox,
		boxrule=1pt,
		boxsep=2pt,
		underlay={
			\coordinate (dotA) at ($(interior.west) + (-0.5pt,0)$);
			\coordinate (dotB) at ($(interior.east) + (0.5pt,0)$);
			\begin{scope}[gray!80!black]
				\fill (dotA) circle (2pt);
				\fill (dotB) circle (2pt);
			\end{scope}
		}
	},
	#1
}
\newcounter{theorem}
\newcounter{definition}
\newcounter{lemma}
\newcounter{claim}
\newcounter{problem}
\newcounter{proposition}
\newcounter{corollary}
\newcounter{construction}
\newcounter{example}
\newcounter{xca}
\newcounter{comments}
\newcounter{remark}
\newcounter{assumption}
\newtheorem{theorem}[theorem]{Theorem}
\newtheorem{lemma}[lemma]{Lemma}

\newtheorem{problem}[problem]{Problem}
\newtheorem{proposition}[proposition]{Proposition}
\newtheorem{corollary}[corollary]{Corollary}

\usepackage[dvipsnames]{xcolor}
\usepackage{url}

\definecolor{blueviolet}{RGB}{75,0,130}   
\definecolor{skyblueurl}{RGB}{0,150,220}  

\usepackage[
colorlinks=true,
linkcolor=blue,   
citecolor=blue,     
urlcolor=magenta     
]{hyperref}
\newtheorem{definition}[definition]{Definition}

\newtheorem{remark}[remark]{Remark}
\newtheorem{assumption}[assumption]{Assumption}

\newcommand{\R}{{\mathbb{R}}}

\newcommand{\f}{\mathcal{F}}

\newcommand{\D}{\mathbb{D}}
\newcommand{\N}{{\mathbb{N}}}

\newcommand{\co}{\mathrm{Co}}

\makeatletter
\newcommand*{\rom}[1]{\expandafter\@slowromancap\romannumeral #1@}
\makeatother
\newcommand{\overbar}[1]{\mkern 1.5mu\overline{\mkern-1.5mu\text#1\mkern-1.5mu}\mkern 1.5mu}

\begin{document}

\title{Passivity-Based Decentralized Safe Policy Synthesis for DC~Microgrids}

\author{Negar Monir$^1$, Mahdieh S. Sadabadi$^2$, and Sadegh Soudjani$^3$

\thanks{* The research of N. Monir is supported by the EPSRC EP/W524700/1 and Newcastle University Global Scholarship. The research of S.~Soudjani is supported by the following grants: EIC 101070802 and ERC 101089047. \textit{(Corresponding author: Negar Monir.)}}
\thanks{$^{1}$ N. Monir is with the School of Computing, Newcastle University, Newcastle upon Tyne, United Kingdom
        {\tt\small (s.seyedmonir2@ncl.ac.uk)}}
\thanks{$^{2}$ M. S. Sadabadi is with the Department of Electrical and Electronic Engineering, The University of Manchester, Manchester, United Kingdom
        {\tt\small (mahdieh.sadabadi@manchester.ac.uk)}}
\thanks{$^{3}$ S. Soudjani is with the Max Planck Institute for Software Systems, Germany, and the University of Birmingham, United Kingdom
        {\tt\small (sadegh@mpi-sws.org)}}}

\maketitle

\begin{abstract}
This paper presents a decentralized framework for safe policy synthesis in interconnected DC microgrids that are composed of distributed generation units (DGUs) under parametric uncertainties and finite-energy disturbances. Each DGU is modeled as a switched affine system, which captures the inherent switching behavior of buck and boost converters and provides a more realistic representation than commonly used averaged models. 
Building on a passivity-based characterization of storage functions, we introduce the notion of safe stability, which combines practical voltage regulation and safety guarantees under parametric uncertainty and interconnection disturbances of bounded energy. A local switching policy is synthesized for each DGU, allowing for a fully decentralized implementation. The proposed framework ensures that the voltage trajectories of the interconnected DC microgrid remain within certified safe sets as they converge to a neighborhood of the desired voltage reference. We validate our approach on a DC microgrid consisting of buck, boost, and mixed converter configurations through three case studies, demonstrating robust voltage regulation and safety preservation in all considered scenarios.
\end{abstract}


\section{Introduction} \label{sec:intro}
\noindent\textbf{Motivation.} 
DC microgrids are spatially distributed systems comprising multiple distributed generation units (DGUs), storage devices, and loads interconnected through electrical networks. This architecture has emerged as a promising solution for integrating renewable energy sources, primarily due to its high efficiency and flexibility. Reliable voltage regulation is essential in these systems, as instability can result in performance degradation or damage to connected components. The voltage control of DC microgrids is challenging due to their interconnected structure, inherent uncertainties, and dynamic interactions among DGUs~\cite{bhaskara2012microgrids, guerrero2010hierarchical, meng2017review}. Existing control strategies are generally classified as either network-level or decentralized approaches. Centralized methods can effectively capture interconnection dynamics but often encounter scalability limitations due to their dependence on global system information. In contrast, decentralized and plug-and-play control architectures are better suited to scalable implementations \cite{guerrero2010hierarchical, zhao2015distributed, meng2017review}.

In DC microgrids, each DGU is interfaced to the network through a DC-DC converter whose switching operation is central to voltage regulation and power flow control. However, many existing approaches rely on averaged models of DC-DC converters that approximate their switching behavior~\cite{middlebrook,krein1990, tucci2016decentralized, tucci2017line, soloperto2018passivity, nahata2020passivity, sun2023passivity}. Although such models facilitate tractable analysis and control design, they do not explicitly represent the switching decisions that govern the operation of power electronic converters.

\begin{figure}
    \centering
    \includegraphics[width=\linewidth]{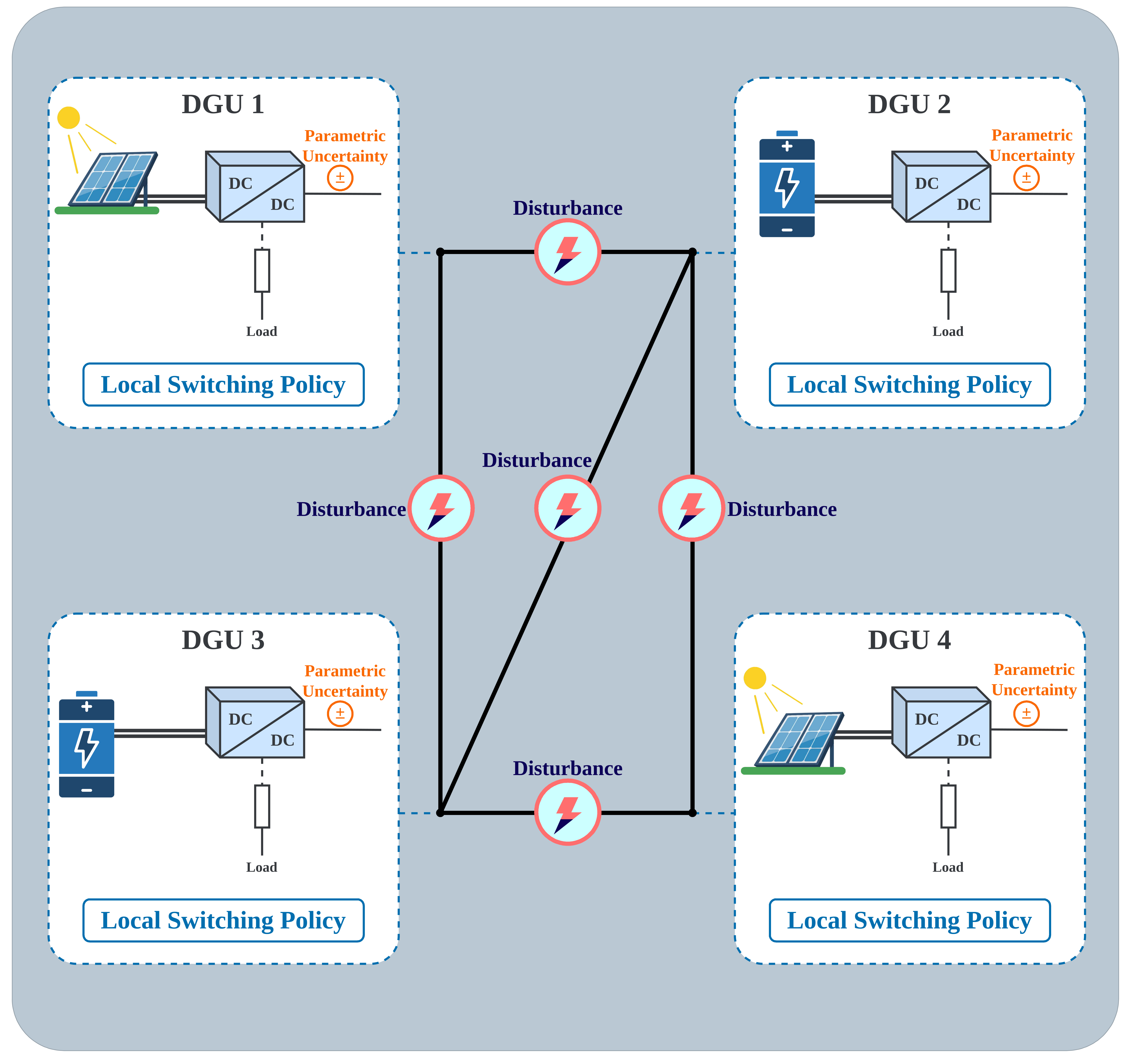}
   \caption{Overview of the interconnected Kron-reduced DC microgrid. Each DGU is an uncertain switched affine subsystem with a local switching policy based on local state information. Parametric uncertainties affect each converter, and electrical couplings among DGUs induce interconnection disturbances.}
    \label{fig overview}
\end{figure}

Voltage safety is a critical requirement in DC microgrids, as deviations beyond prescribed bounds can damage power electronic components, degrade connected loads, and trigger cascading failures. The EN~50160~standard~\cite{cenelec201050160} specifies that supply voltage must remain within ($\pm 10\%$) of nominal under normal operating conditions. Additionally, the IEEE~1547~standard~\cite{IEEE1547} mandates that DGUs withstand defined overvoltage and undervoltage events without disconnecting. In practice, however, maintaining these bounds is challenging due to parametric uncertainties in the model of components, load changes, and disturbances propagating through interconnections among DGUs. This motivates the need for certified safety guarantees that ensure voltage remains within prescribed bounds for all time and under the considered parametric uncertainties and finite-energy interconnection disturbances. To this end, this paper develops a decentralized voltage control method that accounts for switched dynamics, parametric uncertainties, and interconnection effects while providing certified safety and stability guarantees for interconnected DC microgrids.
We use Kron reduction~\cite{dorfler2013kron} to eliminate intermediate nodes from the electrical network. In the resulting model, shown in Fig.~\ref{fig overview}, the DGUs are interconnected by equivalent lines, and the loads are represented at the DGUs' points of common coupling.

\smallskip
\noindent\textbf{Related Work.} 
Various network-level control architectures have been proposed for interconnected converter-interfaced DGUs in DC microgrids. Centralized strategies, while useful for capturing network-wide interactions, depend on global system models and extensive communication, which can restrict scalability and plug-and-play functionality in microgrid applications~\cite{guerrero2010hierarchical, tucci2016decentralized, meng2017review}. As a result, distributed, decentralized, and consensus-based approaches have become prominent for voltage regulation and power sharing in DC microgrids \cite{zhao2015distributed,de2018power,babazadeh2020consensus,han2018stability}. These methods facilitate coordination through local measurements and, in some cases, neighbor-to-neighbor communication.
These approaches typically use averaged or reduced-order converter models and therefore leave the selection of individual switching modes to a separate implementation step.

Passivity and dissipativity theories offer a compositional framework
for analyzing the stability of large-scale interconnected systems
based on local subsystem properties and the interconnection
structure~\cite{willems1972dissipative,arcak2016networks,
arcak2022compositional,martinelli2023interconnection,
arcak2007passivity,zhang2017pid}. These principles have been applied
to develop decentralized and plug-and-play voltage stabilization
schemes for DC microgrids~\cite{soloperto2018passivity,
nahata2020passivity,tucci2017line,sun2023passivity}.

Compositional methods have also been used to establish network-level
safety from local certificates. For stochastic switched systems,
small-gain conditions allow subsystem barrier certificates to be
combined to bound the probability of reaching an unsafe set~\cite{nejati2020compositional}. Dissipativity has
also been used to compose data-driven safety certificates for
continuous-time systems~\cite{lavaei2023compositional}. In power
systems, assume--guarantee contracts have been used to verify
temporal specifications for a nonlinear DC
microgrid~\cite{monir2025contracts} and to synthesize decentralized
controllers for frequency regulation~\cite{wooding2026robust}.
For the DC microgrids considered here, certifying voltage safety
requires a bound on transient voltage deviations under parametric
uncertainty and finite-energy disturbances.

Switched affine models offer a natural representation for converter-based DGUs by capturing the distinct continuous dynamics associated with respective discrete switching modes in DC-DC power electronic converters. At the subsystem level, extensive investigations have been conducted on stability analysis and robust switching control for DC-DC converters \cite{deaecto2010switched,deaecto2016stability,albea2020robust,dore2026set,monir2025robust}. These methods are essential for designing switching laws and invariant sets for individual switched affine systems. However, extending these synthesis methods to interconnected networks poses additional challenges due to dynamic couplings and disturbances induced by interconnections. Among the limited studies addressing switched models of DC-DC converters at the network level, \cite{albea2021hybrid} introduces a hybrid dynamical control architecture for DC microgrids that utilizes consensus algorithms and singular perturbation analysis, with a primary focus on current sharing. This framework is based on hierarchical coordination structures and does not provide decentralized synthesis of switching policies or safety guarantees in the presence of parametric uncertainties and finite-energy interconnection disturbances. Decentralized switching control for local stabilization of
interconnected switched affine systems has also been demonstrated
on interconnected DC-DC converters~\cite{desouza2025decentralized}.
The works reviewed above leave open the question of how to synthesize local switching policies that certify voltage safety for interconnected converters under parametric uncertainty and finite-energy disturbances.

\noindent\textbf{Contributions.} 
This paper addresses the gap between network-level microgrid control methods and component-level switched affine synthesis techniques. It builds upon the work \cite{monir2025robust} on policy synthesis for uncertain switched affine systems and introduces a decentralized policy synthesis for safe voltage control of interconnected DC microgrids composed of uncertain switched affine DGUs. The proposed approach integrates dissipativity-based compositional analysis with robust switching policy synthesis for hybrid converter-interfaced DGU models. The main contributions of this work are as follows:

\begin{enumerate}[label=(\roman*)]
\item A \emph{safe stability} notion is introduced for interconnected switched systems subject to finite-energy interconnection disturbances. Using passivity-inspired storage functions, this formulation combines practical regulation with set-based safety by ensuring convergence to a neighborhood of the desired reference while keeping trajectories within certified safe sets.

\item Dissipativity-based compositional conditions are developed for interconnected switched subsystems. 
These conditions provide sufficient criteria for network-level safe stability and lead to a constructive local switching policy based on locally available state information.

\item The proposed framework is specialized to DC microgrids composed of DGUs interfaced through heterogeneous buck and boost converters, modeled as uncertain switched affine systems with parametric uncertainties. This builds on our previous work \cite{monir2025robust}, which synthesizes min-type switching policies for general continuous-time uncertain switched affine systems via scenario optimization with probabilistic robustness guarantees. In contrast, the present paper enforces the synthesis conditions at the vertices of the uncertainty set, providing deterministic guarantees for every admissible parameter realization, and addresses interconnected buck and boost DGUs subject to finite-energy interconnection disturbances. This extension explicitly accounts for network-induced couplings that are absent in isolated converter models, while retaining a decentralized implementation based on local switching policies.

\item The effectiveness of the proposed approach is evaluated through three interconnected DC microgrid case studies involving buck, boost, and mixed buck and boost converter configurations. The simulations illustrate voltage regulation and safety preservation within certified safe sets under parametric uncertainties and interconnection disturbances.
\end{enumerate}

\noindent\textbf{Outline.} 
The rest of this paper is organized as follows. Section~\ref{sec pre} introduces preliminaries, modeling framework for interconnected switched systems, and problem formulation. Section~\ref{sec safe stable} presents the dissipativity-based compositional analysis of interconnected switched systems under finite-energy interconnection disturbances. Section~\ref{sec compos} introduces the safe stability notion and the compositional passivity-based conditions for certifying it. Section~\ref{sec dcmg} specializes the proposed framework to DC microgrids and describes corresponding modeling and synthesis steps. Section~\ref{sec cs} presents case studies and simulation results on interconnected DC microgrids. Finally, Section~\ref{sec conc} concludes the paper and highlights potential directions for future work.

\section{Notation and Preliminaries} \label{sec pre}
In this paper, $\N$,  $\R$, $\R^{n}$, and $\R^{n \times m}$ denote, respectively, the sets of natural numbers including zero, real numbers, the n-dimensional Euclidean space, and the set of $n \times m$ real matrices. For a positive integer $\mathcal{P}$, let $\N_{\mathcal{P}} := \{1,2,\dots, \mathcal{P}\}$. The symbols $\boldsymbol{0}$ and $\boldsymbol{I}$ denote zero and identity matrices of appropriate dimensions, $\boldsymbol{0}_{n\times m}$ indicates the $n\times m$ matrix of zeros, and $\boldsymbol{I}_{n}$ is the identity matrix with dimensions of $n \times n$. The notation $\mathsf{diag}(a_1,\ldots,a_N)$ denotes the diagonal matrix with scalar elements $a_i$ on the diagonal and zeros elsewhere. For matrices $x_i \in \mathbb{R}^{m_i \times n_i}$, $\mathsf{blkdiag}(x_1,\dots,x_N)$ is the block-diagonal matrix with blocks $x_i$ on the main diagonal and zeros elsewhere. For any $M \in \R^{n \times n}$, the notation $M\succ0$ ($M\prec 0$) means $M$ is symmetric and positive (negative) definite, and the notation $M\succeq0$ ($M\preceq 0$) means $M$ is symmetric and semi-positive (semi-negative) definite. For real vectors or matrices, ${M}^{\top}$ refers to their transpose. For matrix $M$, $[M]_{i j}$ indicates the element in row~$i$ and column~$j$. The concatenation of two matrices $A$ and $B$ of appropriate dimensions in a row is denoted by $[A,B]$ and in a column by $[A;B]$. For matrices $X_{(\pi,i)}$, $\pi\in \N_\mathcal{P}$, of the same dimension, their convex combination is denoted by $X_{(\lambda,i)} := \sum_{\pi\in \N_\mathcal{P}} \lambda_\pi X_{(\pi,i)}$, where $\lambda=[\lambda_1,\ldots,\lambda_\mathcal{P}]^\top\in\Lambda_\mathcal{P}$ and $\Lambda_\mathcal{P}:=\left\{\lambda\in\mathbb{R}^{\mathcal{P}}_{\ge 0}\mid \sum_{\pi\in \N_\mathcal{P}}\lambda_\pi=1\right\}$. A square matrix is said to be Hurwitz stable if all its eigenvalues have strictly negative real parts. The Euclidean norm is denoted by $|\cdot|$, and the $\mathcal{L}_2$ norm of a signal $u$ is denoted by $\|\cdot\|_2$, defined as $\|u\|_2^2 = \int_0^\infty |u(t)|^2\,dt$.

\noindent\textbf{Algebraic graph theory:} We denote an undirected graph by $\mathcal{G}(\mathcal{V}, \mathcal{E})$, where $\mathcal{V}=\{1, \ldots, N\}$ represents the set of nodes and $\mathcal{E} \subseteq \{\{i,j\} \mid i,j\in\mathcal{V},\ i\neq j\}$ identifies the set of edges as unordered pairs of distinct nodes, with $q:=|\mathcal{E}|$. Since edges are unordered pairs of distinct nodes, the graph contains no self-loops and $(i,j)$ and $(j,i)$ refer to the same edge. For a node $i \in \mathcal{V}$, we define $\mathcal{N}_i=\{j \in \mathcal{V} \mid \{i, j\} \in \mathcal{E}\}$ as the set of neighbors of node $i$.

\subsection{Individual Subsystems}
Consider an interconnection of $N$ subsystems, with each subsystem $\Sigma_i$, $i \in \mathbb{N}_N$, modeled as a continuous-time switched system characterized by
\begin{align}
    \Sigma_i:\left\{\begin{array}{l}
\dot{x}_i(t)=f_{(\pi_i,i)}\left(x_i(t), w_i(t)\right)\!, \\
y_i(t)=h_i\left(x_i(t)\right)\!,
\end{array}\right.
\label{eq: general nonlinear subsys}
\end{align}
where \(x_i(t)\in\mathbb{X}_i\), \(w_i(t)\in\mathbb{W}_i\), and \(y_i(t)\in\mathbb{Y}_i\) denote the state, internal input, and output of subsystem \(i\), respectively, with \(\mathbb{X}_i\subseteq\mathbb{R}^{n_i}\), \(\mathbb{W}_i\subseteq\mathbb{R}^{m_i}\), and \(\mathbb{Y}_i\subseteq\mathbb{R}^{p_i}\). The index \(i\in\mathbb{N}_N\) identifies the subsystem, while \(\pi_i(t)\in\mathbb{N}_{\mathcal{P}_i}\) denotes the active switching mode of subsystem \(i\). For each mode \(\pi_i\in\mathbb{N}_{\mathcal{P}_i}\), \(f_{(\pi_i,i)}(.):\mathbb{X}_i\times\mathbb{W}_i\rightarrow\mathbb{R}^{n_i}\) is a nonlinear vector field that is locally Lipschitz continuous in $(x_i,w_i)$, and \(h_i:\mathbb{X}_i\rightarrow\mathbb{R}^{p_i}\) denotes the corresponding output mapping satisfying \(h_i(0)=0\). The tuple \((\pi_i,i)\) specifies the vector field associated with mode \(\pi_i\) of subsystem \(i\). Individual modes are not required to share a common equilibrium; an operating point is instead induced by a convex combination of the modes, as formalized in Section~\ref{sec dcmg}. A local switching policy will later be defined as a state-dependent rule that selects the active mode \(\pi_i(t)\).

\subsection{Interconnected Network} \label{sec:interconnected network}
Consider the interconnection structure of the subsystems~\eqref{eq: general nonlinear subsys}. Let \(d(t)\in\mathbb{R}^{m}\) denote the external interconnection disturbance, and \(\xi(t)\in\mathbb{R}^{p}\) denote a performance output used to characterize the effect of the disturbance on the interconnected network, with $m$ and $p$ being the disturbance and performance dimensions of the interconnection. The relation between subsystem inputs, subsystem outputs, the disturbance, and the performance output is given by
\begin{align} \label{eq:performance augmented}
    \begin{bmatrix}
        w \\
        \xi
    \end{bmatrix}
    =
    \Upsilon
    \begin{bmatrix}
        y \\
        d
    \end{bmatrix}\!\!,
    \qquad
    \Upsilon =
    \begin{bmatrix}
        \Upsilon_{wy} & \Upsilon_{wd} \\
        \Upsilon_{\xi y} & \Upsilon_{\xi d}
    \end{bmatrix}\!\!,
\end{align}
where the submatrices of \(\Upsilon\) are constant matrices of compatible dimensions, and $x:=[x_1;\ldots;x_N]$, $w:=[w_1;\ldots;w_N]$, and $y:=[y_1;\ldots;y_N]$ denote the stacked state, internal input, and output vectors, which take values in the product sets $\mathbb{X}$, $\mathbb{W}$, and $\mathbb{Y}$ obtained as the Cartesian products of the subsystem sets $\mathbb{X}_i$, $\mathbb{W}_i$, and $\mathbb{Y}_i$ over $i\in\N_N$, respectively.

The above interconnection of subsystems \(\Sigma_i\), \(i\in\mathbb{N}_N\), gives the interconnected network \(\Sigma\), defined as
\begin{align} \label{eq: general interconnected network}
    \Sigma:\left\{\begin{array}{l}
\dot{x}(t)=f_{\pi}\left(x(t), d(t)\right)\!, \\
\xi(t)=h\left(x(t), d(t)\right)\!,
\end{array}\right.
\end{align}
where the internal variables $w$ and $y$ are eliminated through~\eqref{eq:performance augmented}, i.e., $y=[h_1(x_1);\ldots;h_N(x_N)]$ and $w=\Upsilon_{wy}y+\Upsilon_{wd}d$, so that $f_\pi(x,d):=\left[f_{(\pi_1,1)}(x_1,w_1);\ldots;f_{(\pi_N,N)}(x_N,w_N)\right]$ and $h(x,d):=\Upsilon_{\xi y}y+\Upsilon_{\xi d}d$, with $\pi:=[\pi_1;\ldots;\pi_N]$ collecting the local modes $\pi_i\in\N_{\mathcal{P}_i}$. In the absence of disturbances, $w=\Upsilon_{wy}y$ describes the coupling among subsystems.

We seek decentralized switching policies ensuring convergence and safety under finite-energy disturbances, $\|d\|_2^2\le\beta$, with safety defined as follows.

\begin{definition}[Safety Property] \label{def: safety property}
Given an initial set $\mathcal{I}\subseteq\mathbb{X}$, an unsafe set
$\mathcal{U}\subseteq\mathbb{X}$, and a bound
$\beta\geq 0$, the interconnected system is safe under a given
switching policy if, for every $x(0)\in\mathcal{I}$ and every
disturbance $d(\cdot)$ satisfying $\|d\|_2^2\leq\beta$, every
resulting trajectory satisfies $x(t)\notin\mathcal{U}$ for all $t\geq 0$.
\end{definition}

\subsection{Problem Statement} \label{prblm st}
The decentralized safe policy synthesis problem considered in this paper is formulated as follows.

\begin{resp1}
\begin{problem}
\label{prblm. general}
Consider the interconnected system \(\Sigma\) described in \eqref{eq: general nonlinear subsys}--\eqref{eq: general interconnected network}. Design local switching policies $\pi_i:\mathbb{X}_i\to\mathbb{N}_{\mathcal{P}_i}$ for subsystems \(\Sigma_i\), \(i \in \mathbb{N}_N\), where $\pi_i$ depends only on the local state $x_i(t)$. 
The goal is to ensure that, for every $x(0)\in\mathcal{I}$ and every
disturbance $d(\cdot)$ satisfying $\|d\|_2^2\leq\beta$, each
closed-loop trajectory (i) converges to a neighborhood of the desired
operating point and (ii) remains in the prescribed safe set
$\mathbb{X}\setminus\mathcal{U}$ for all $t\geq 0$.
\end{problem}
\end{resp1}

\section{Decentralized Safe Stability Synthesis}\label{sec safe stable}

\subsection{Dissipative Systems} \label{sec pass analysis}
Following~\cite{willems1972dissipative, arcak2016networks, arcak2022compositional}, dissipativity of the subsystems in~\eqref{eq: general nonlinear subsys} is defined as follows.

\begin{definition}[Dissipative System] \label{def: dissipative}
The subsystem in~\eqref{eq: general nonlinear subsys} operating under a switching policy $\pi_i:\mathbb{X}_i\rightarrow\mathbb{N}_{\mathcal{P}_i}$ is dissipative with respect to a supply rate \(\mathcal{S}_i:\mathbb{W}_i\times\mathbb{Y}_i\rightarrow\mathbb{R}\) if there exists a continuously differentiable storage function \(\mathcal{B}_i:\mathbb{X}_i\rightarrow\mathbb{R}_{\geq 0}\), with \(\mathcal{B}_i(0)=0\), such that
\begin{align} \label{eq: dissi cond}
    \nabla \mathcal{B}_i(x_i)^{\top} f_{(\pi_i(x_i),i)}(x_i, w_i) 
    \leq \mathcal{S}_i(w_i, y_i),
\end{align}
for all \(x_i\in\mathbb{X}_i\) and \(w_i\in\mathbb{W}_i\), where $y_i=h_i(x_i)$.
\end{definition}

Throughout, each subsystem is assumed dissipative with a positive definite storage function and the quadratic supply rate
\begin{align} \label{eq: quad supply rate}
    \mathcal{S}_i (w_i,y_i) 
    =
    \begin{bmatrix}
        w_i \\
        y_i
    \end{bmatrix}^{\top}
    \!\!\underbrace{\begin{bmatrix}
        X_i^{11} & X_i^{12} \\
        X_i^{21} & X_i^{22}
    \end{bmatrix}}_{X_i}
    \begin{bmatrix}
        w_i \\
        y_i
    \end{bmatrix}\!\!,
\end{align}
where \(X_i=X_i^\top\), \(X_i^{11} \in \mathbb{R}^{m_i \times m_i}\), \(X_i^{12} \in \mathbb{R}^{m_i \times p_i}\), \(X_i^{21} \in \mathbb{R}^{p_i \times m_i}\), and \(X_i^{22} \in \mathbb{R}^{p_i \times p_i}\). For \(p_i=m_i\), the choice
\begin{equation} \label{eq: X i passive}
    X_i = \begin{bmatrix}
        \boldsymbol{0}_{m_i \times m_i} & \frac{1}{2}\boldsymbol{I}_{m_i} \\
        \frac{1}{2}\boldsymbol{I}_{m_i} & -\varepsilon_i \boldsymbol{I}_{m_i}
    \end{bmatrix}\!\!,\quad \varepsilon_i \ge 0,
\end{equation}
corresponds to \emph{passivity} when \(\varepsilon_i=0\) and \emph{output strict passivity} when \(\varepsilon_i>0\) \cite{arcak2016networks, arcak2022compositional}; that is, passivity is the special case of dissipativity obtained with the supply rate~\eqref{eq: X i passive}, and it is the notion used in the remainder of the paper.

\subsection{Compositional Stability Analysis}
\label{sec composition}
As candidate Lyapunov function we take the sum of the local storage functions,
\begin{equation} \label{eq: storage func sys}
    \mathcal{B}(x) = \sum_{i=1}^N \mathcal{B}_i(x_i).
\end{equation}
Summing~\eqref{eq: dissi cond} over $i\in\mathbb{N}_N$ and eliminating $w=\Upsilon_{wy}y$, the aggregate supply rate is
\begin{align}
\begin{bmatrix} w\\ y \end{bmatrix}^{\!\top}
\mathbf X
\begin{bmatrix} w\\ y \end{bmatrix}
&=
y^\top
\begin{bmatrix}
\Upsilon_{wy}\\
\boldsymbol I
\end{bmatrix}^{\!\top}
\mathbf X
\begin{bmatrix}
\Upsilon_{wy}\\
\boldsymbol I
\end{bmatrix}y,
\label{eq: supply block}
\end{align}
with $\mathbf X$ the block matrix whose four blocks are $\mathsf{blkdiag}(X_1^{jk},\ldots,X_N^{jk})$, $j,k\in\{1,2\}$.
\begin{proposition}[\cite{arcak2016networks}, Proposition 2.1] \label{prop: dissipativity}
    Suppose $d\equiv 0$. If 
    \begin{equation} \label{eq: dissipativity}
        \begin{bmatrix}
        \Upsilon_{wy} \\
        \boldsymbol{I}
    \end{bmatrix}^\top \mathbf{X} \begin{bmatrix}
        \Upsilon_{wy} \\
        \boldsymbol{I}
    \end{bmatrix}\preceq0,
    \end{equation}
then $\mathcal{B}(x(t))$ in~\eqref{eq: storage func sys} is non-increasing along the trajectories of~\eqref{eq: general interconnected network}. If, in addition, $f_{(\pi_i,i)}(0,0)=0$ for all $i\in\mathbb{N}_N$ and $\pi_i\in\mathbb{N}_{\mathcal{P}_i}$, then $x=0$ is stable and~\eqref{eq: storage func sys} is a Lyapunov function.
\end{proposition}
For the passivity supply rate~\eqref{eq: X i passive}, with $\psi=\sum_{i=1}^N m_i$ and $\Xi=\mathsf{blkdiag}(\varepsilon_1 \boldsymbol{I}_{m_1},\cdots,\varepsilon_N \boldsymbol{I}_{m_N})$,
\begin{equation} \label{eq: passive X matrix}
    \mathbf{X} = \begin{bmatrix}
        \boldsymbol{0}_{\psi \times \psi} & \frac{1}{2}\boldsymbol{I}_{\psi} \\
        \frac{1}{2}\boldsymbol{I}_{\psi} & -\Xi
    \end{bmatrix}\!\!,
\end{equation}
and~\eqref{eq: dissipativity} is equivalent to
\begin{equation}
    (\Upsilon_{wy}-\Xi)+(\Upsilon_{wy}-\Xi)^\top \preceq 0. \label{eq: passivity cond}
\end{equation}
Since $\Xi\succeq\boldsymbol{0}$, the above inequality holds for any number of subsystems and any interconnection gains whenever $$\Upsilon_{wy}+\Upsilon_{wy}^{\top}\preceq\boldsymbol{0}.$$

\subsection{Performance Under Interconnection Disturbances} \label{sec com perf}
Performance is specified by the supply rate
\begin{equation} \label{eq:performance supply rate}
    \bar{\mathcal{S}}(d,\xi)=\begin{bmatrix}
        d \\
        \xi   
    \end{bmatrix}^\top \!\! W \begin{bmatrix}
        d \\
        \xi   
    \end{bmatrix}\!\!,
\end{equation}
where \(W\) encodes the objective, e.g., an \(\mathcal{L}_2\)~gain from \(d\) to \(\xi\). Substituting~\eqref{eq:performance augmented} into the requirement that the aggregate local supply rate be dominated by \(\bar{\mathcal{S}}(d,\xi)\) gives the following.

\begin{proposition}[\cite{arcak2016networks}, Proposition 5.1] \label{prop:performance}
    Suppose each $\Sigma_i$ in~\eqref{eq: general nonlinear subsys} is dissipative with the supply rate~\eqref{eq: quad supply rate} and storage function $\mathcal{B}_i(\cdot)$ with $\mathcal{B}_i(0)=0$ and $\mathcal{B}_i(x_i) \geq 0$ for all $x_i\in\mathbb{X}_i$. If
    \begin{align}\label{eq: performance criteria}
        &\begin{bmatrix}
        \Upsilon_{wy} & \Upsilon_{wd} \\
        \boldsymbol{I} & \boldsymbol{0} \\
        \boldsymbol{0} & \boldsymbol{I} \\
        \Upsilon_{\xi y} & \Upsilon_{\xi d}
    \end{bmatrix}^\top \!\!\! \begin{bmatrix}
        \mathbf{X} & \boldsymbol{0} \\
        \boldsymbol{0} & -W
    \end{bmatrix} \begin{bmatrix}
        \Upsilon_{wy} & \Upsilon_{wd} \\
        \boldsymbol{I} & \boldsymbol{0} \\
        \boldsymbol{0} & \boldsymbol{I} \\
        \Upsilon_{\xi y} & \Upsilon_{\xi d}
    \end{bmatrix} \preceq 0,
    \end{align}
with $\mathbf{X}$ as in~\eqref{eq: supply block}, then the interconnected system is dissipative with respect to~\eqref{eq:performance supply rate}, and~\eqref{eq: storage func sys} is a storage function.
\end{proposition}

\subsection{Safety Under Interconnection Disturbances}
\label{sec: finite energy interconnection dist}

To certify the safety property of Definition~\ref{def: safety property}, we employ the \(\mathcal{L}_2\)-reachability supply rate \(\bar{\mathcal{S}}(d,\xi)=|d|^2\), whose time integral is \(\|d\|_2^2\), with \(d,\xi\in\mathbb{R}^{\psi}\), i.e.,~\eqref{eq:performance supply rate} with
\begin{equation}\label{eq: W}
    W = \begin{bmatrix}
        \boldsymbol{I}_\psi & \boldsymbol{0}_{\psi \times \psi} \\
        \boldsymbol{0}_{\psi \times \psi} & \boldsymbol{0}_{\psi \times \psi}
    \end{bmatrix}\!\!.
\end{equation}
If~\eqref{eq: performance criteria} holds with this \( W \), then \( \mathcal{B}(x(t)) \leq \mathcal{B}(x(0))+\|d\|_2^2\) for all \( t \geq 0 \). Hence, for initial states in a set \(\mathcal{I} \subseteq \Omega_\alpha := \{x:\mathcal{B}(x)\le\alpha\}\) and \(\|d\|_2^2\le\beta\), trajectories remain in \(\Omega_{\alpha+\beta}\), and safety is guaranteed if \(\mathcal{U}\subseteq \Omega_{\alpha+\beta}^c\). The following theorem gives the resulting reachability bound and
a sufficient condition, expressed in terms of the local storage
functions, for a state to belong to $\Omega_{\alpha+\beta}$.

    \begin{figure*}[t]
       \rule{\textwidth}{0.1pt}
   \begin{align} \label{eq: perf cond passive 2}
        \begin{bmatrix}
        \Upsilon_{wy} & \Upsilon_{wd} \\
        \boldsymbol{I} & \boldsymbol{0} \\
        \boldsymbol{0} & \boldsymbol{I} \\
        \Upsilon_{\xi y} & \Upsilon_{\xi d}
    \end{bmatrix}^\top \begin{bmatrix}
        \begin{bmatrix}
        \boldsymbol{0}_{\psi \times \psi} & \frac{1}{2}\boldsymbol{I}_{\psi} \\
        \frac{1}{2}\boldsymbol{I}_{\psi} & -\Xi
    \end{bmatrix} & \boldsymbol{0}_{2\psi \times 2\psi} \\
        \boldsymbol{0}_{2\psi \times 2\psi} & -\begin{bmatrix}
        \boldsymbol{I}_\psi & \boldsymbol{0}_{\psi \times \psi} \\
        \boldsymbol{0}_{\psi \times \psi} & \boldsymbol{0}_{\psi \times \psi}
    \end{bmatrix}
    \end{bmatrix} \begin{bmatrix}
        \Upsilon_{wy} & \Upsilon_{wd} \\
        \boldsymbol{I} & \boldsymbol{0} \\
        \boldsymbol{0} & \boldsymbol{I} \\
        \Upsilon_{\xi y} & \Upsilon_{\xi d}
    \end{bmatrix} \preceq 0.
    \end{align}
   \rule{\textwidth}{0.1pt}
    \end{figure*}
\begin{theorem} \label{prop: compositional inv}
    Let $\boldsymbol{\gamma}^{\alpha}
    =[\gamma^{\alpha}_1,\ldots,\gamma^{\alpha}_N]^\top$ satisfy
    $\boldsymbol{\gamma}^{\alpha}\in\Gamma$, where
    \(
        \Gamma =
        \left\{
        \boldsymbol{\gamma}\in\mathbb{R}^{N}_{\geq0}
        \mid
        \sum_{i\in\N_N}\gamma_i=1
        \right\}.
    \)
    Moreover, let $\beta_i\ge0$, $i\in\N_N$, denote the given per-subsystem disturbance-energy budgets, \emph{i.e.}, $\|d_i\|_2^2\le\beta_i$, with $\beta:=\sum_{i\in\N_N}\beta_i$.
    Suppose that the initial condition satisfies
    $x(0)\in\Omega_\alpha$, where
    $\Omega_\alpha := \{x\in\mathbb{X}\mid \mathcal{B}(x)\le \alpha\}$.
    If the disturbance satisfies $\|d\|_2^2\le \beta$, then the reachable
    trajectories are contained in
    \(
        \Omega_{\alpha+\beta}
        :=
        \{x\in\mathbb{X}\mid \mathcal{B}(x)\le \alpha+\beta\}.
    \)
    Moreover, for any $x:=\left[x_1 ; \ldots ; x_N\right]$, if
    \(
        \mathcal{B}_i(x_i)
        \le
        \gamma_i^{\alpha}\alpha+{\beta_i},
     \forall i\in\N_N,
    \)
    then $x\in\Omega_{\alpha+\beta}$, equivalently,
    $\mathcal{B}(x)\le \alpha+\beta$.
\end{theorem}
\begin{proof}
    From the finite-energy reachability argument, if
    $x(0)\in\Omega_\alpha$ and $\|d\|_2^2\le\beta$, then
    \[
        \mathcal{B}(x(t))
        \le
        \mathcal{B}(x(0))+\|d\|_2^2
        \le
        \alpha+\beta,
        \qquad \forall t\ge 0.
    \]
    Hence, the reachable trajectories are contained in
    $\Omega_{\alpha+\beta}$. Now, suppose that
    \(
        \mathcal{B}_i(x_i)
        \le
        \gamma_i^{\alpha}\alpha+\beta_i,
         \forall i\in\N_N .
    \)
    According to~\eqref{eq: storage func sys}, we have
    \begin{align*}
        \mathcal{B}(x)
        &=
        \sum_{i=1}^{N}\mathcal{B}_i(x_i) \le
        \sum_{i=1}^{N}
        \left(\gamma_i^{\alpha}\alpha+\beta_i\right) \\
        &=
        \alpha\sum_{i=1}^{N}\gamma_i^{\alpha}
        +
        \sum_{i=1}^{N}\beta_i =
        \alpha+\beta,
    \end{align*}
    where the last equality follows from
    $\boldsymbol{\gamma}^{\alpha}\in\Gamma$ and $\beta=\sum_{i\in\N_N}\beta_i$.
    Therefore, $x\in\Omega_{\alpha+\beta}$, which concludes the proof.
\end{proof}
\begin{remark}
    To enforce the condition \(\mathcal{B}(x) \leq \alpha+\beta\) for the interconnected network in a decentralized manner, we select a vector \(\boldsymbol{\gamma}^{\alpha} \in \Gamma\), as defined in Theorem~\ref{prop: compositional inv}, while the per-subsystem disturbance budgets $\beta_i$ are prescribed, with $\beta=\sum_{i\in\N_N}\beta_i$. Our goal is to satisfy the decentralized initial condition
    \(
        \mathcal{B}_i(x_i(0))
        \leq
        \gamma_i^{\alpha}\alpha
    \)
    for every subsystem \(i \in \mathbb{N}_N\), so that $\mathcal{B}(x(0))\le\alpha$ and, by Theorem~\ref{prop: compositional inv}, $\mathcal{B}(x(t))\le\alpha+\beta$ along the trajectories. The vector \(\boldsymbol{\gamma}^{\alpha}\) distributes the initial-storage bound \(\alpha\) among the subsystems; the simplest choice is \(\gamma_i^{\alpha} = \frac{1}{N}\) for all \(i \in \mathbb{N}_N\). Nonetheless, different choices of \(\boldsymbol{\gamma}^{\alpha}\) distribute the allowable initial-storage bound among subsystems in different ways. This may introduce conservatism, but
    it allows the initial-storage bound to be checked locally. Note that the allocation governs the initial sets and the aggregation of the local certificates; it does not assert that each $\mathcal{B}_i$ remains below its allocated budget along trajectories.
\end{remark}

\section{Compositional Passivity-Based Safe Stability} \label{sec compos}
For passive systems subject to finite-energy disturbances, the compositional condition in Proposition~\ref{prop:performance} can be reduced to the following proposition.

\begin{proposition} \label{prop:performance passive}
Suppose each subsystem \(\Sigma_i\), defined in~\eqref{eq: general nonlinear subsys}, is dissipative with the quadratic supply rate~\eqref{eq: quad supply rate} and storage function \(\mathcal{B}_i(\cdot)\). Moreover, assume that \(\mathcal{B}_i(0)=0\) and \(\mathcal{B}_i(x_i) \geq 0\) for all \(x_i\in\mathbb{X}_i\). Assume further that \(\mathbf{X}\), defined in~\eqref{eq: supply block}, takes the passive form in~\eqref{eq: passive X matrix}, meaning that the local supply rates correspond to passivity. Let the \(\mathcal{L}_2\)-reachability supply rate \(\bar{\mathcal{S}}(d,\xi)=|d|^2\) be employed. If the following matrix inequality holds:
    \begin{equation} \label{eq: cond perf passive 1}
        \begin{bmatrix}
            \Upsilon_{wy}+\Upsilon_{wy}^\top-2\Xi && \Upsilon_{wd} \\
            \Upsilon_{wd}^\top &&  -2\boldsymbol{I}
        \end{bmatrix} \preceq 0,
    \end{equation}
then the interconnected system is dissipative with respect to the supply rate~\eqref{eq:performance supply rate}, and~\eqref{eq: storage func sys} is a storage function. If $\Upsilon_{wy}+\Upsilon_{wy}^{\top}\preceq\boldsymbol{0}$ and $\Xi-\frac{1}{4}\Upsilon_{wd}\Upsilon_{wd}^{\top}\succeq\boldsymbol{0}$, then~\eqref{eq: cond perf passive 1} is satisfied.
\end{proposition}
\begin{proof}
 Consider Proposition~\ref{prop:performance} with passive $\mathbf{X}( X_1, \cdots, X_N)$ as in~\eqref{eq: passive X matrix}, and supply rate~\eqref{eq:performance supply rate} with $W$ in~\eqref{eq: W}. The inequality in~\eqref{eq: performance criteria} can be rewritten as~\eqref{eq: perf cond passive 2}. Then, inequality~\eqref{eq: perf cond passive 2} can be reformulated as~\eqref{eq: cond perf passive 1}. Here, consider that the interconnection between the internal input $w$ and the output $y$ satisfies $\Upsilon_{wy} + \Upsilon_{wy}^\top \preceq \boldsymbol{0}$. The inequality~\eqref{eq: cond perf passive 1} can be rewritten as
\begin{equation} \label{eq: inequality 4}
    \begin{bmatrix}
            2\Xi-\left(\Upsilon_{wy}+\Upsilon_{wy}^{\top}\right) && -\Upsilon_{wd} \\
            -\Upsilon_{wd}^\top && 2\boldsymbol{I}
        \end{bmatrix} \succeq 0.
\end{equation}
Since \(2\boldsymbol{I}\succ0\), applying the Schur complement~\cite{ouellette1981schur} to~\eqref{eq: inequality 4} gives the equivalent condition
\begin{align} 
        \Xi - \frac{1}{2}\left(\Upsilon_{wy}+\Upsilon_{wy}^{\top}\right) - \frac{1}{4} \Upsilon_{wd}\Upsilon_{wd}^\top \succeq 0, \label{eq: reduced cond}
    \end{align}
Since $-\frac{1}{2}\left(\Upsilon_{wy}+\Upsilon_{wy}^{\top}\right)\succeq\boldsymbol{0}$, condition~\eqref{eq: reduced cond}, and hence~\eqref{eq: cond perf passive 1}, is satisfied whenever $\Xi-\frac{1}{4}\Upsilon_{wd}\Upsilon_{wd}^{\top}\succeq\boldsymbol{0}$. If \(\Upsilon_{wd}=\mathsf{diag}(\eta_1,\ldots,\eta_{\psi})\), then
\(
\Upsilon_{wd}\Upsilon_{wd}^{\top}
=
\mathsf{diag}(\eta_1^2,\ldots,\eta_{\psi}^2).
\)
Therefore,~\eqref{eq: reduced cond} holds whenever each diagonal entry of \(\Xi\) is at least the corresponding value \(\frac{\eta_j^2}{4}\), \(j\in\mathbb{N}_{\psi}\). This concludes the proof.    
\end{proof}
\begin{remark}
When each subsystem has a single internal input and output, \emph{i.e.}, \(m_i=p_i=1\) for all \(i\in\mathbb{N}_N\), we have \(\psi=N\) and \(\Xi=\mathsf{diag}(\varepsilon_1,\ldots,\varepsilon_N)\).
In this case, if
$\Upsilon_{wy}+\Upsilon_{wy}^{\top}\preceq 0$ and
$\Upsilon_{wd}=\mathsf{diag}(\eta_1,\ldots,\eta_N)$,
then~\eqref{eq: reduced cond} is satisfied whenever
\[
    \varepsilon_i \geq \frac{\eta_i^2}{4}, \quad i\in\mathbb{N}_N.
\]
This single-input single-output case will be used in the DC microgrid application considered in Section~\ref{sec dcmg}.
\end{remark}

The preceding results establish the basis for defining the \emph{safe stability} property. In particular, Section~\ref{sec pass analysis} introduced strict output passivity, Section~\ref{sec composition} and Proposition~\ref{prop: dissipativity} provided the compositional passivity condition, and Section~\ref{sec com perf} characterized performance under interconnection disturbances. Moreover, Definition~\ref{def: safety property} introduced the finite-energy safety property and Section~\ref{sec: finite energy interconnection dist} showed how to certify it, while Theorem~\ref{prop: compositional inv} 
gave the corresponding network reachability bound. Finally, Proposition~\ref{prop:performance passive} gave the compositional passivity-based condition for safety under finite-energy interconnection disturbances. We now formally define the \emph{safe stability} property for the interconnected network in~\eqref{eq: general interconnected network} as follows.
\begin{definition}[Safe Stability] \label{def safe stablity} Consider an interconnected network defined in~\eqref{eq: general interconnected network}, composed of subsystems of the form~\eqref{eq: general nonlinear subsys}, where the interconnection disturbance satisfies the finite-energy bound $\|d\|_2^2 \leq \beta$ and the initial state satisfies $x(0)\in\mathcal{I} \subseteq \Omega_{\alpha}$, for some $\alpha,\beta\in\mathbb{R}_{\geq0}$. The interconnected network in~\eqref{eq: general interconnected network} is said to be \emph{safely stable} if, for every such disturbance and initial condition, its trajectories remain within the safe set $\Omega_{\alpha+\beta}$ for all $t\ge0$, thereby avoiding any prescribed unsafe set $\mathcal{U}\subseteq(\Omega_{\alpha+\beta})^{c}$, and converge to a neighborhood of the origin.
\end{definition}

\smallskip

To certify safe stability of~\eqref{eq: general interconnected network} compositionally and provide a solution for Problem~\ref{prblm. general}, we consider interconnections satisfying $\Upsilon_{wy}+\Upsilon_{wy}^{\top}\preceq\boldsymbol{0}$ with a diagonal disturbance channel $\Upsilon_{wd} = \mathsf{diag}(\eta_1,\ldots,\eta_\psi)$, and enforce the following conditions:
    \begin{enumerate}[label=(\roman*)]
        \item Each subsystem is dissipative with respect to the supply rate relating $w_i$ and $y_i$, 
        which can be formulated as~\eqref{eq: dissi cond} with quadratic supply rate in~\eqref{eq: quad supply rate}. \label{Cond dissipate}
        \item  The system has equal internal input and output dimensions, and $X_i$ in the quadratic supply rate in~\eqref{eq: quad supply rate} can be designed as~\eqref{eq: X i passive} with $\varepsilon_i>0$, which indicates output strict passivity from the internal input $w$ to the output $y$. 
        \label{Cond passivate}
        \item There exists \(\boldsymbol{\gamma}^{\alpha}\in\Gamma\) such that the initial state of each subsystem satisfies
\( \mathcal{B}_i(x_i(0))\le \gamma_i^{\alpha}\alpha,\)
\( \forall i\in\N_N .\)
Summing these local inequalities gives $\mathcal{B}(x(0))\leq\alpha$,
as required by Theorem~\ref{prop: compositional inv}.
\label{Cond Safety}
\item Each diagonal entry of \(\Xi\) is at least the corresponding value \(\frac{\eta_j^2}{4}\), \(j\in\mathbb{N}_{\psi}\), where \(\Xi\) is defined in~\eqref{eq: passive X matrix}. For scalar internal input or output channels, this condition reduces to \(\varepsilon_i\geq \frac{\eta_i^2}{4}\), \(i\in\mathbb{N}_N\). This condition ensures the compositional safety of the interconnected network in~\eqref{eq: general interconnected network} under finite-energy interconnection disturbances. 
For each channel with $\eta_j\neq 0$, the bound in
condition~\ref{Cond comp safe} implies that the corresponding
passivity index is strictly positive.
\label{Cond comp safe}
    \end{enumerate}
These conditions will be established for DC microgrids in the next section as follows.
Conditions~\ref{Cond passivate} and~\ref{Cond comp safe} will be enforced by Theorem~\ref{the: main} under the implemented switching policy, while the exact condition~\ref{Cond dissipate} will be replaced by the biased dissipation inequality~\eqref{eq: hlanda inequality}, whose effect will be characterized by Theorem~\ref{the: practical}; condition~\ref{Cond Safety} will be certified by Lemma~\ref{lem: sos safety}.

\section{Application to DC Microgrids}
\label{sec dcmg}
This section begins by presenting a dynamic model of a low-voltage power-electronic-interfaced DC microgrid comprising multiple DGUs connected through power lines. The DGU models are then described, after which the decentralized safe policy synthesis problem is solved for this DC microgrid setting.

\subsection{Physical Layer Modeling}
\begin{figure}
\centering
    \includegraphics[width=.9\linewidth]{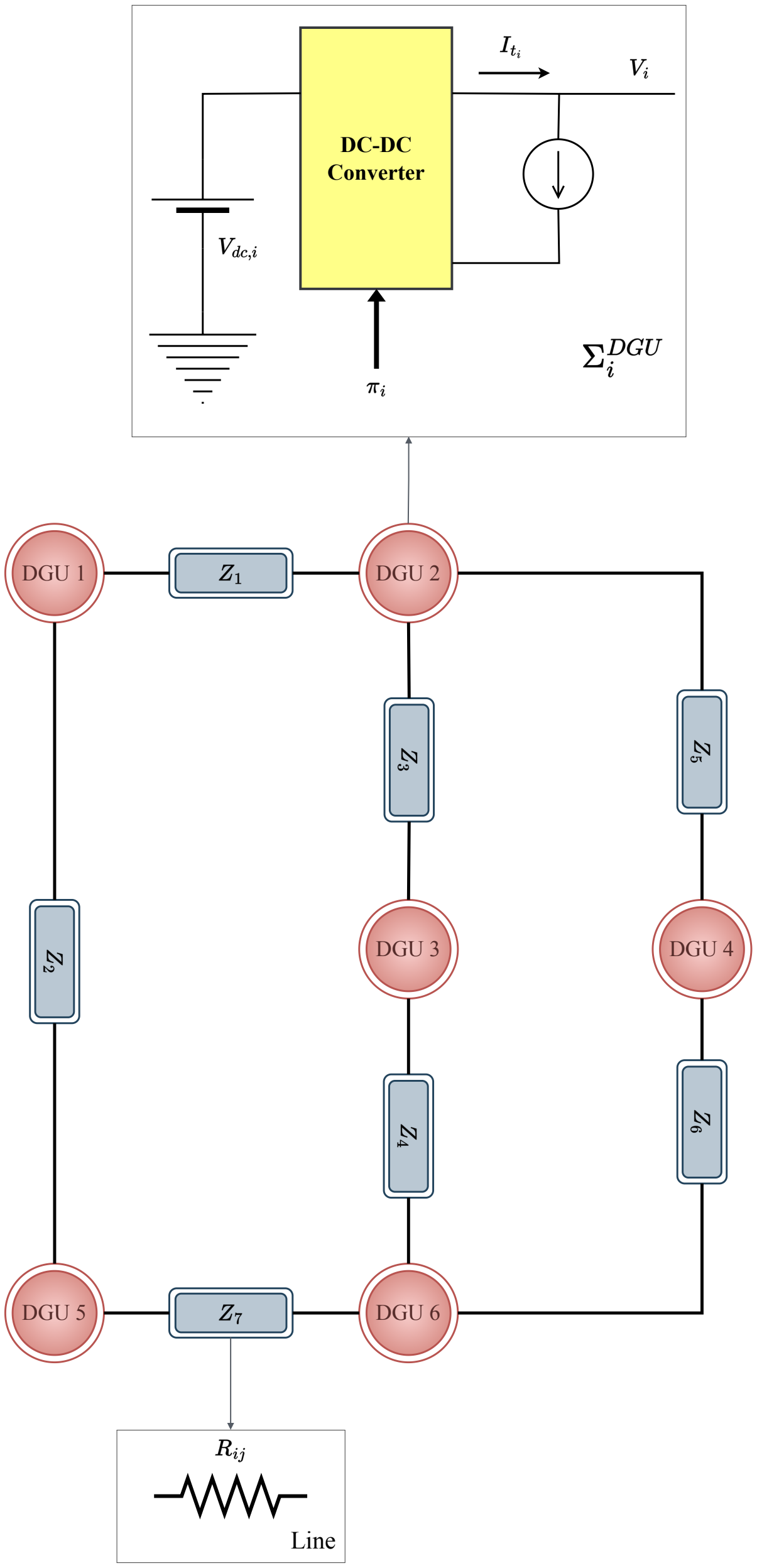}
    \caption{Diagram representation of the physical layer of a DC microgrid with interconnected power-electronics-interfaced DGUs.} \label{Fig1}
\end{figure}

Consider a low-voltage DC microgrid composed of $N$ converter-interfaced DGUs with ZI (constant
impedance and constant current) loads, interconnected by $q$ power lines. The load-connected topology, in which each load appears at the point of common coupling of a DGU, is obtained from a general interconnection of DGUs and loads by Kron reduction~\cite{dorfler2013kron}, which eliminates the intermediate nodes of the electrical network.
The purely resistive representation of the power lines corresponds to the quasi-stationary line approximation, justified for predominantly resistive low-voltage DC lines~\cite{tucci2016decentralized}. Fig.~\ref{Fig1} depicts the diagram representation of the physical layer of a DC microgrid. The physical layer is modeled as an interconnected system of \(N\) subsystems, where each subsystem represents a DGU connected to its neighbors via power lines at the point of common coupling (PCC). The set of neighbors of DGU \(i\) is denoted by \(\mathcal{N}_i\subseteq\mathbb{N}_N\). Each DGU exchanges power with its neighbors through resistive lines. In the absence of disturbances, the internal input $w_i$ of DGU $i$ is the net line current injected at its PCC. By Kirchhoff's and Ohm's laws, $w_i=\sum_{j\in\mathcal{N}_i}\frac{V_j-V_i}{R_{ij}}$, where $R_{ij}=R_{ji}>0$ is the resistance of the line connecting DGUs $i$ and $j$. Hence $w=\Upsilon_{wy}y$ with
\begin{equation}\label{eq: inter w y}
[\Upsilon_{wy}]_{ij}:=\left\{
\begin{array}{rl}
\frac{1}{R_{ij}}, & j \in \mathcal{N}_i,\\
-\sum_{k\in\mathcal{N}_i}\frac{1}{R_{ik}}, & j = i,\\
0, & \text{otherwise},
\end{array}
\quad i,j\in\mathbb{N}_N.
\right.
\end{equation}
The dynamics of subsystem~\(i\), \(i\in\mathbb{N}_N\), representing a converter-interfaced DGU connected to the network through power lines, are modeled as a switched affine system. Each DC-DC converter is modeled either as a buck converter or as a boost converter. Hence, the general model for subsystem~\(i\) in~\eqref{eq: general nonlinear subsys} is specialized to the following DGU model:
\begin{align}
    \Sigma_i^\text{DGU}:\left\{\begin{array}{l}
\dot{x}_i(t)=A_{(\pi_i,i)} x_i(t) + B_{(\pi_i,i)} + D_i w_i(t), \\
y_i(t)= C_i x_i(t),
\end{array}\right.
\label{eq: switched subsys}
\end{align}
where \(x_i(t)=[V_i(t)\; I_{t_i}(t)]^\top \in \mathbb{X}_i \subseteq \mathbb{R}^2\) is the state vector, with \(V_i(t)\) denoting the PCC voltage and \(I_{t_i}(t)\) the converter current. The active switching mode satisfies \(\pi_i(t)\in\mathbb{N}_2\), while \(w_i(t)\in\mathbb{W}_i\subseteq\mathbb{R}\) and \(y_i(t) =V_i(t) \in\mathbb{Y}_i\subseteq\mathbb{R}\) denote the internal input and output of DGU \(i\), respectively. Since \(w_i(t)\) and \(y_i(t)\) are scalar for each DGU, we have
\(m_i=p_i=1\) for all \(i\in\mathbb{N}_N\), and therefore
\(\psi=\sum_{i=1}^N m_i=N\). 

The state space matrices in~\eqref{eq: switched subsys} are defined as follows for the case that the DC-DC converter is a buck converter:
\begin{align}\label{eq: sas buck}
    &A_{(1,i)}=A_{(2,i)}= \begin{bmatrix}
	    -\frac{1}{C_{t_i}R_i} &\frac{1}{C_{t_i}}\\ -\frac{1}{L_{t_i}} & -\frac{R_{t_i}}{L_{t_i}}
	\end{bmatrix},\nonumber \\
    &B_{(1,i)}=\begin{bmatrix}
	    -\frac{I_i^*}{C_{t_i}}  & \frac{V_{dc,i}}{L_{t_i}}
	\end{bmatrix}^\top, \ B_{(2,i)}=\begin{bmatrix}
	    -\frac{I_i^*}{C_{t_i}}  & 0
	\end{bmatrix}^\top, \nonumber\\ 
	& D_{i}=\begin{bmatrix}
	     \frac{1}{C_{t_i}} & 0
	\end{bmatrix}^\top, \ C_i= \begin{bmatrix}
        1 & 0
    \end{bmatrix},
\end{align}
where $I_i^*$ is the constant current of DGU~$i$.

The state space matrices in Equation~\eqref{eq: switched subsys} are specified below for the case in which the DC-DC converter is a boost converter:
\begin{align}\label{eq: sas boost}
       &A_{(1,i)}= \begin{bmatrix}
	    -\frac{1}{C_{t_i}R_i} &0\\ 0 & -\frac{R_{t_i}}{L_{t_i}}
	\end{bmatrix}, \ A_{(2,i)}=\begin{bmatrix}
        -\frac{1}{C_{t_i}R_i} &\frac{1}{C_{t_i}}\\ -\frac{1}{L_{t_i}} & -\frac{R_{t_i}}{L_{t_i}}\end{bmatrix}, \nonumber\\ 
&B_{(1,i)}=B_{(2,i)}=\begin{bmatrix} -\frac{I_i^*}{C_{t_i}} & \frac{V_{dc,i}}{L_{t_i}} \end{bmatrix}^\top, 
	D_{i}=\begin{bmatrix} \frac{1}{C_{t_i}} & 0\end{bmatrix}^\top, \nonumber\\
    &C_i= \begin{bmatrix}
        1 & 0
    \end{bmatrix}.
\end{align}

In the state-space models of the buck and boost converters in~\eqref{eq: sas buck}
and~\eqref{eq: sas boost}, \(C_{t_i}\), \(L_{t_i}\), and \(R_{t_i}\) denote the
capacitance, inductance, and parasitic resistance of the DC-DC converter of DGU \(i\),
respectively. Moreover, \(V_{dc,i}\) is the input-side DC voltage, \(R_i\) is the load
resistance, and \(R_{ij}\) is the resistance of the power line connecting DGU \(i\)
to DGU \(j\), \(j\in\mathcal{N}_i\). 

Due to load variation and parameter uncertainties, $R_{t_i}$ and $R_i$ are uncertain and take values in prescribed intervals, $R_{t_i} = \hat{R}_{t_i} + \Delta R_{t_i} \in [\underbar{R}_{t_i},\overbar{R}_{t_i}]$ and $R_{i} = \hat{R}_{i} + \Delta R_{i} \in [\underbar{R}_{i},\overbar{R}_{i}]$. Accordingly, the matrix \(A_{(\pi_i,i)}\) is subject to bounded parametric uncertainties, while $B_{(\pi_i,i)}$ is fixed for the uncertainty model considered.
They can be written as \(A_{(\pi_i,i)}=\hat{A}_{(\pi_i,i)}+\Delta A_{(\pi_i,i)}\) and \(B_{(\pi_i,i)}=\hat{B}_{(\pi_i,i)}+\Delta B_{(\pi_i,i)}\), where \(\hat{A}_{(\pi_i,i)}\) and \(\hat{B}_{(\pi_i,i)}\) are nominal matrices. The nominal matrices are obtained by evaluating $A_{(\pi_i,i)}$ and $B_{(\pi_i,i)}$ at the nominal parameter values $(\hat{R}_{t_i},\hat{R}_i)$. Moreover, inspection of~\eqref{eq: sas buck} and~\eqref{eq: sas boost}
shows that $B_{(\pi_i,i)}$ does not depend on $(R_{t_i},R_i)$; hence $\Delta B_{(\pi_i,i)}=0$, $\hat{B}_{(\pi_i,i)}=B_{(\pi_i,i)}$. 

The interconnection of the subsystems $\Sigma^\text{DGU}_i$ in~\eqref{eq: switched subsys} forms the DC microgrid $\Sigma^{\text{DCM}}$, which is an interconnected network of subsystems $\Sigma^\text{DGU}_i$, and is defined as
\begin{align} \label{eq: dcm interconnected network} 
\Sigma^{\text{DCM}}:\left\{\begin{array}{l} \dot{x}(t)=A_\pi x(t) + B_\pi + \eta\,Dd(t), \\ 
y(t)=C x(t), \end{array}\right. 
\end{align}
where $x$, $y$, and $w$ are the stacked state, output, and internal input vectors defined in Section~\ref{sec:interconnected network}, and the static matrix $\Upsilon_{wy}$ in \eqref{eq: inter w y} establishes the coupling of these subsystems.
The DC microgrid is affected by a finite-energy interconnection disturbance as described in Section~\ref{sec: finite energy interconnection dist}, \emph{i.e.}, $w(t)=\Upsilon_{wy}y(t)+\eta\,d(t)$, where $\Upsilon_{wd}=\eta\boldsymbol{I}_N$ and $\eta>0$ is the gain of the disturbance channel, hence $\eta_i=\eta$ and $\varepsilon_i\ge\frac{\eta^2}{4}$ in condition~\ref{Cond comp safe} of the compositional certificate.
Here, \(d(t):=[d_1(t);\ldots;d_N(t)]\in\mathbb{R}^N\) represents the disturbance vector and satisfies
 $\|d\|_2^2 \le \beta$. Likewise, $A_\pi:=\mathsf{blkdiag}\left(A_{(\pi_1,1)}, \ldots, A_{(\pi_N,N)}\right)+D\,\Upsilon_{wy}\,C$. Furthermore, $B_\pi:=\left[B_{(\pi_1,1)}; \ldots; B_{(\pi_N,N)}\right]$, $D:=\mathsf{blkdiag}(D_1; \ldots; D_N )$, $C:=\mathsf{blkdiag}(C_1, \ldots, C_N)$, and $\pi=[\pi_1;\ldots;\pi_N] \in \prod_{i=1}^N\N_2$.

The following lemma establishes, in a stronger form, the property $\Upsilon_{wy}+\Upsilon_{wy}^{\top}\preceq\boldsymbol{0}$ required by the passivity condition in~\eqref{eq: passivity cond}.

\begin{lemma}\label{lem: interconnection}
    The interconnection matrix $\Upsilon_{wy}$ in~\eqref{eq: inter w y} satisfies $\Upsilon_{wy}\preceq\boldsymbol{0}$, with
    \begin{equation*}
       y^\top\Upsilon_{wy}\,y=-\sum_{(i,j)\in\mathcal{E}}\frac{(y_i-y_j)^2}{R_{ij}},
    \end{equation*}
    \emph{i.e.}, $(-y^\top\Upsilon_{wy}\,y)$ equals the total power dissipated in the power lines.
\end{lemma}

\begin{proof}
    Symmetry follows from $[\Upsilon_{wy}]_{ij}=[\Upsilon_{wy}]_{ji}=\frac{1}{R_{ij}}$ for $j\in\mathcal{N}_i$, since $R_{ij}=R_{ji}$. Collecting the terms of $y^\top\Upsilon_{wy}\,y$ associated with each line $(i,j)\in\mathcal{E}$, the diagonal entries contribute $-\frac{y_i^2+y_j^2}{R_{ij}}$ and the off-diagonal entries contribute $\frac{2y_iy_j}{R_{ij}}$, which sum to $-\frac{(y_i-y_j)^2}{R_{ij}}$. Since $R_{ij}>0$, the quadratic form is non-positive for all $y$, which concludes the proof.
\end{proof}
Since $\Upsilon_{wy}\preceq\boldsymbol{0}$ by Lemma~\ref{lem: interconnection}, the local choice $\varepsilon_i\ge\frac{\eta^2}{4}$ is sufficient for~\eqref{eq: reduced cond} irrespective of the network topology and the line resistances, and can therefore be enforced by each DGU without any network-level verification.
The following assumption will be considered to define the set of allowable operating points for 
the system dynamics in~\eqref{eq: switched subsys}.

\begin{assumption} \label{ass: operating point}
The desired operating point \(\bar{x}_i\) belongs to the set of admissible
operating points
\begin{equation}
        \f_i := \{\bar{x}_i \in \R^{2}\mid  \exists \lambda \in \Lambda_{\mathcal{P}_i}: \hat{A}_{(\lambda,i)} \bar{x}_i + \hat{B}_{(\lambda,i)} + D_i\bar{w}_i = 0\}, 
        \label{eq. operating points}
\end{equation}
where
\[\hat{A}_{(\lambda,i)}:=\sum_{\pi_i\in\mathbb{N}_{P_i}}\lambda_{\pi_i}\hat A_{(\pi_i,i)}, \quad  \hat{B}_{(\lambda,i)}:=\sum_{\pi_i\in\mathbb{N}_{P_i}}\lambda_{\pi_i}\hat B_{(\pi_i,i)}.\]
Moreover, \(\hat A_{(\lambda,i)}\) is assumed to be Hurwitz stable. Here,
\begin{equation}
    \label{eq:nominal_current}
    \bar{w}_i=\sum_{j\in\mathcal{N}_i}\frac{V^d_j-V^d_i}{R_{ij}}
\end{equation}
is the equilibrium line current injected into DGU $i$, which depends only on the desired voltages of DGU $i$ and its neighbors and on the line resistances, and is computed offline.
\end{assumption}

\begin{remark}\label{rem: operating point}
The set $\mathcal{F}_i$ in~\eqref{eq. operating points} consists of the equilibria that the nominal dynamics of DGU $i$ can attain through a convex combination of its modes, with $\lambda$ ranging over the unit simplex $\Lambda_{\mathcal{P}_i}$. If $\bar{x}_i\notin\mathcal{F}_i$, no switching signal can maintain the state of~\eqref{eq: switched subsys} at $\bar{x}_i$, and convergence to $\bar{x}_i$ cannot be achieved by any switching policy. Assumption~\ref{ass: operating point} is therefore a requirement on the choice of the desired operating point rather than a restriction of the proposed method. When a desired point $x_i^d\in\mathbb{R}^2$ is given for both the voltage and the current, it can be replaced by its projection $\bar{x}_i := \arg\min_{x_i' \in \mathcal{F}_i} |x_i' - x_i^d|$, at the cost of a steady-state offset $|\bar{x}_i-x_i^d|$. Since the objective here is voltage regulation, we instead prescribe only the desired voltage $V_i^d$ and set $\bar{x}_i=[V_i^d\;\bar{I}_{t_i}]^\top$, where the current $\bar{I}_{t_i}$ and the weight $\lambda$ are the unknowns of the two scalar equations in~\eqref{eq. operating points}. For the models in~\eqref{eq: sas buck} and~\eqref{eq: sas boost}, these equations are solved in closed form, which gives $\bar{x}_i\in\mathcal{F}_i$ with no offset in the regulated voltage; Assumption~\ref{ass: operating point} then holds whenever the resulting $\lambda$ belongs to $\Lambda_{\mathcal{P}_i}$, which is the case for desired voltages within the operating range of the converter.
\end{remark}

Let $\bar{x}:=[\bar{x}_1;\ldots;\bar{x}_N]$, $\bar{y}:=C\bar{x}$, and $\bar{w}:=\Upsilon_{wy}\bar{y}$, whose entries $\bar{w}_i$ are the equilibrium line currents of Assumption~\ref{ass: operating point}, and define the deviations $\tilde{w}:=w-\bar{w}$ and $\tilde{y}:=y-\bar{y}$. Introducing the error variable $e_i(t) := x_i(t) - \bar{x}_{i}$, the resulting error dynamics for subsystem~\eqref{eq: switched subsys} can be written as
\begin{align}
    \Sigma_i^\text{error}:\left\{\begin{array}{l}
\dot{e}_{i}(t)=A_{{(\pi_i,i)}} e_{i}(t)+L_{{(\pi_i,i)}}+D_i \tilde{w}_i,\\
		\tilde{y}_i(t)=C_i e_i(t),
\end{array}\right.
\label{eq. error dy}
\end{align}
where $L_{{(\pi_i,i)}} = A_{{(\pi_i,i)}} \bar{x}_{i} + B_{{(\pi_i,i)}} + D_i\bar{w}_i$. This can be rewritten as $L_{(\pi_i,i)} = \hat{L}_{(\pi_i,i)} + \Delta L_{(\pi_i,i)}$, where $\hat{L}_{(\pi_i,i)}= \hat{A}_{{(\pi_i,i)}} \bar{x}_{i} + \hat{B}_{{(\pi_i,i)}} + D_i\bar{w}_i$ and $\Delta L_{(\pi_i,i)} = \Delta A_{(\pi_i,i)} \bar{x}_{i} + \Delta B_{(\pi_i,i)}$; since the line resistances are not subject to uncertainty, $\bar{w}_i$ is known exactly and does not contribute to $\Delta L_{(\pi_i,i)}$, and since $\Delta B_{(\pi_i,i)}=0$, the uncertainty in $L_{(\pi_i,i)}$ is induced by $\Delta A_{(\pi_i,i)}$ alone, \emph{i.e.}, $\Delta L_{(\pi_i,i)}=\Delta A_{(\pi_i,i)}\bar{x}_i$. Moreover, since $\bar{w}=\Upsilon_{wy}\bar{y}$, the deviations satisfy $\tilde{w}=\Upsilon_{wy}\tilde{y}+\eta\,d$, so the error network has the same interconnection matrix $\Upsilon_{wy}$ and the same disturbance channel as $\Sigma^{\text{DCM}}$; this amounts
 to shifting the storage functions to the network-induced operating point, in the spirit of equilibrium-independent dissipativity~\cite{arcak2016networks}. Note that both $A_{(\pi_i,i)}$ and $L_{(\pi_i,i)}$ are uncertain, which can be expressed as a convex hull
\begin{equation}
    [A_{(\pi_i,i)},L_{(\pi_i,i)}] \in \co ([A_{(\pi_i,i)}^\kappa,L_{(\pi_i,i)}^\kappa])_{\kappa \in \mathbb{D}},\,\,\,  \forall \pi_i \in\N_{\mathcal{P}_i}, \label{politopic uncertainity moimdp}
\end{equation}
generated by a finite number of matrices $A_{(\pi_i,i)}^\kappa$ and $L_{(\pi_i,i)}^\kappa$, where $\kappa\in\mathbb{D}$. The vertices $[A^{\kappa}_{(\pi_i,i)},L^{\kappa}_{(\pi_i,i)}]$ are obtained by evaluating the pair $[A_{(\pi_i,i)},L_{(\pi_i,i)}]$ jointly at the corners of the parameter box $(R_{t_i},R_i)\in[\underbar{R}_{t_i},\overbar{R}_{t_i}]\times[\underbar{R}_{i},\overbar{R}_{i}]$. Since every uncertain entry of $A_{(\pi_i,i)}$ and $L_{(\pi_i,i)}$ depends affinely on $(\frac{1}{R_i},R_{t_i})$, the convex hull of these jointly evaluated vertices contains all admissible realizations and preserves the correlation induced by $L_{(\pi_i,i)} = A_{(\pi_i,i)}\bar{x}_{i} + B_{(\pi_i,i)} + D_i\bar{w}_i$.

The interconnected network of error dynamics, $\Sigma^\text{error}$, corresponds to the interconnected network $\Sigma^\text{DCM}$ defined in Equation~\eqref{eq: dcm interconnected network} and can be defined similarly.

Based on the DC microgrid model outlined above and the error dynamics in~\eqref{eq. error dy}, the remainder of this section solves Problem~\ref{prblm. general} for the microgrid setting, namely, it designs a local switching policy for each DGU such that the error $e_i$ of each subsystem and the stacked error $e:=[e_1;\ldots;e_N]$ of the interconnected network are safely stabilized in the sense of Definition~\ref{def safe stablity}.

\subsection{Decentralized Passivity-Based Safe Policy Synthesis}\label{sec: synthesis}
This section introduces a passivity-based method for synthesizing a local safe policy for each DGU. The objective is to stabilize the error dynamics described in Equation~\eqref{eq. error dy}, while ensuring the safe stability property defined in Definition~\ref{def safe stablity}. To achieve this, we consider the structure of the storage function for each subsystem in a quadratic form: $\mathcal{B}_i(e_i) = \frac{1}{2}e_i^{\top} P_i e_i$, where \( P_i \succ 0 \). Following the dissipativity condition in Definition~\ref{def: dissipative}, we adopt a min-type switching policy inspired by~\cite{deaecto2010switched}, selected to minimize $\nabla \mathcal{B}_i(e_i)^{\top} f_{(\pi_i,i)}(e_i, \tilde{w}_i)$, which equals $e_i^\top P_i ( A_{{(\pi_i,i)}} e_i + L_{{(\pi_i,i)}} + D_i \tilde{w}_i)$ in the error dynamics of the DC microgrid. Since the term $e_i(t)^\top P_iD_i\tilde{w}_i(t)$ does not depend on the switching mode $\pi_i$, it is omitted, and the local switching policy is selected as
\begin{align} \label{eq: policy 2}
    \pi_i(t) &=  \arg\min_{\pi_i\in\mathbb{N}_2} e_i(t)^\top P_i ( A_{{(\pi_i,i)}} e_i(t) + L_{{(\pi_i,i)}}).
\end{align}

We consider switching signals generated by the proposed policy that are piecewise constant and have finitely many switching instants on every compact time interval. Hence, Zeno behavior is excluded, and the closed-loop trajectories are understood as classical/Carath\'eodory solutions between switching instants. Since the continuous state and the storage function are continuous at switching instants, the derived dissipation inequalities extend over the complete switched trajectory. 
The following theorem provides sufficient conditions for constructing the storage function \(\mathcal{B}_i(e_i)\) and the local switching policy \(\pi_i(t)\) that solve Problem~\ref{prblm. general} for the DC microgrid.

\begin{theorem}
Consider the DC microgrid $\Sigma^{\text{DCM}}$ defined in~\eqref{eq: dcm interconnected network}, 
composed of individual subsystems $\Sigma_i^{\text{DGU}}$ as in~\eqref{eq: switched subsys} for 
$i \in \N_N$, and let the corresponding error dynamics be given by~\eqref{eq. error dy}. 
Given scalars $0<\mu_i<1$ and $\sigma_i>0$, $\forall i \in \N_N$, suppose there exist  a positive definite matrix $P_i \succ 0$, positive semi-definite matrices $Q_i \succeq 0$, and $S_i \succeq 0$, 
vectors 
$\boldsymbol{\gamma}^{\alpha} = [\gamma_1^{\alpha},\dots,\gamma_N^{\alpha}]^\top \in \Gamma$, and scalars $\varepsilon_i \ge \frac{\eta^2}{4}$, $\varrho_i\ge0,  \forall i \in \N_N$ such that the following conditions hold:
\begin{subequations} \label{eq main the conds}
    \begin{equation} \label{eq: Cond a}
    P_iA_{{(\lambda,i)}}^\kappa+(A_{{(\lambda,i)}}^\kappa)^\top P_i+2\varepsilon_i C_i^\top C_i+Q_i+2S_i\preceq0, \forall \kappa \in \D, 
    \end{equation}
    \begin{equation} \label{eq: Cond b}
        [P_i]_{11} = C_{t_i}, \quad [P_i]_{12} =[ P_i]_{21} =0, \quad [P_i]_{22} > 0,
    \end{equation}
    \begin{equation} \label{eq: Cond c}
    {\setlength{\arraycolsep}{2pt}\begin{bmatrix}
        (1-\mu_i)Q_i & -P_i \Delta L_{(\pi_i,i)}^{\kappa} \\
        -(\Delta L_{(\pi_i,i)}^{\kappa})^\top P_i & \mu_i\varrho_i
    \end{bmatrix}} \succeq 0,\ \forall (\kappa,\pi_i) \in \D\times\N_2,
    \end{equation}
    \begin{equation} \label{eq: Cond d}
        -S_i \preceq P_i\Delta A^{\kappa}_{(\pi_i,i)}+(\Delta A^{\kappa}_{(\pi_i,i)})^{\top}P_i \preceq S_i, \ \forall (\kappa,\pi_i) \in \D\times\N_2,
    \end{equation}
    \begin{equation} \label{eq: Cond e}
        Q_i \succeq \sigma_i P_i,
    \end{equation}
\end{subequations}
where $\Delta A^{\kappa}_{(\pi_i,i)}:=A^{\kappa}_{(\pi_i,i)}-\hat{A}_{(\pi_i,i)}$ and $\Delta L^{\kappa}_{(\pi_i,i)}:=L^{\kappa}_{(\pi_i,i)}-\hat{L}_{(\pi_i,i)}$, $\kappa\in\D$, and $\nu:=\min_{i\in\N_N}\mu_i\sigma_i$, $c:=\frac{1}{2}\sum_{i\in\N_N}\mu_i\varrho_i$. Then, under the implemented switching policy given by~\eqref{eq: policy star}, the trajectories of the interconnected network of error dynamics satisfy the comparison inequality~\eqref{eq: comparison ineq} for every admissible parameter realization.
\label{the: main}
\end{theorem}
\begin{proof}
We now establish the dissipation inequality along the implemented switching rule, which selects the mode using the nominal matrices. Let
$$s_{(\pi_i,i)}(e_i):=e_i^\top P_i(\hat{A}_{(\pi_i,i)}e_i+\hat{L}_{(\pi_i,i)})$$ denote the nominal selection score, and let $\pi^{\mathrm{sel}}_i$ denote the selected mode, \emph{i.e.}, the minimizer of $s_{(\pi_i,i)}(e_i)$ over $\pi_i\in\N_2$. Since $C_i = \begin{bmatrix} 1 & 0 \end{bmatrix}$ and $D_i = \begin{bmatrix} \frac{1}{C_{t_i}} & 0 \end{bmatrix}^\top$ in both buck and boost converters, according to equations \eqref{eq: sas buck} and \eqref{eq: sas boost}, the identity $P_iD_i=C_i^\top$ is equivalent to $[P_i]_{11}=C_{t_i}$ and $[P_i]_{12}=[P_i]_{21}=0$, which is precisely condition~\eqref{eq: Cond b}. Hence $e_i^\top P_iD_i\tilde{w}_i=\tilde{w}_i\tilde{y}_i$ with $\tilde{y}_i=C_ie_i$. The derivative of the storage function along the error dynamics~\eqref{eq. error dy} under the selected mode therefore satisfies
\begin{align}
\label{eq: ldr glanda}
\nabla\mathcal{B}_i(e_i)^\top f_{(\pi^{\mathrm{sel}}_i,i)}(&e_i,\tilde{w}_i) = s_{(\pi^{\mathrm{sel}}_i,i)}(e_i) + \tilde{w}_i\tilde{y}_i \nonumber\\
& + e_i^\top P_i\! \big(\Delta A_{(\pi^{\mathrm{sel}}_i,i)}e_i+\Delta L_{(\pi^{\mathrm{sel}}_i,i)}\big),
\end{align}
where $\Delta A_{(\pi^{\mathrm{sel}}_i,i)}$ and $\Delta L_{(\pi^{\mathrm{sel}}_i,i)}$ are the deviations of the realized matrices from their nominal values, which belong to the convex hulls of the vertex deviations $\Delta A^{\kappa}_{(\pi^{\mathrm{sel}}_i,i)}$ and $\Delta L^{\kappa}_{(\pi^{\mathrm{sel}}_i,i)}$, $\kappa\in\D$.
Since $\pi^{\mathrm{sel}}_i$ minimizes the nominal score,
$$s_{(\pi^{\mathrm{sel}}_i,i)}(e_i)\le\sum_{\pi_i\in\N_2}\lambda_{\pi_i}s_{(\pi_i,i)}(e_i)=e_i^\top P_i\hat{A}_{(\lambda,i)}e_i$$
for the $\lambda\in\Lambda_2$ of Assumption~\ref{ass: operating point}, where $\hat{L}_{(\lambda,i)}=0$ by~\eqref{eq. operating points}. Writing $\hat{A}_{(\lambda,i)}=A_{(\lambda,i)}-\Delta A_{(\lambda,i)}$, condition~\eqref{eq: Cond a} implies, for every admissible realization by convexity over the vertices,
$$e_i^\top P_iA_{(\lambda,i)}e_i\le-\varepsilon_i\tilde{y}_i^2-\frac{1}{2}e_i^\top Q_ie_i-e_i^\top S_ie_i,$$
while condition~\eqref{eq: Cond d} gives $\pm\,e_i^\top P_i\Delta A_{(\pi_i,i)}e_i\le\frac{1}{2}e_i^\top S_ie_i$ for every mode and every admissible realization. Hence $s_{(\pi^{\mathrm{sel}}_i,i)}(e_i)\le-\varepsilon_i\tilde{y}_i^2-\frac{1}{2}e_i^\top Q_ie_i-\frac{1}{2}e_i^\top S_ie_i$, and the term $e_i^\top P_i\Delta A_{(\pi^{\mathrm{sel}}_i,i)}e_i\le\frac{1}{2}e_i^\top S_ie_i$ in~\eqref{eq: ldr glanda} cancels the remaining $S_i$-term. Moreover, condition~\eqref{eq: Cond c} implies that, for every $e_i\in\R^{2}$, every $\kappa\in\D$, and every $\pi_i\in\N_2$,
\begin{equation*}
    \left[e_i;1\right]^\top\begin{bmatrix}(1-\mu_i)Q_i & -P_i\Delta L^{\kappa}_{(\pi_i,i)}\\ -(\Delta L^{\kappa}_{(\pi_i,i)})^\top P_i & \mu_i\varrho_i\end{bmatrix}\left[e_i;1\right]\ge0,
\end{equation*}
 \emph{i.e.}, $2(\Delta L^{\kappa}_{(\pi_i,i)})^\top P_ie_i \le (1-\mu_i)\,e_i^\top Q_ie_i+\mu_i\varrho_i$; being affine in $\Delta L^{\kappa}_{(\pi_i,i)}$, this bound extends to $\Delta L_{(\pi^{\mathrm{sel}}_i,i)}$. Combining the above bounds in~\eqref{eq: ldr glanda} yields
\begin{align}\label{eq: hlanda inequality}
\nabla\mathcal{B}_i(e_i)^\top &f_{(\pi^{\mathrm{sel}}_i,i)}(e_i,\tilde{w}_i) \nonumber\\
&\le \tilde{w}_i\tilde{y}_i-\varepsilon_i\tilde{y}_i^2 -\frac{\mu_i}{2}\!\left(e_i^\top Q_ie_i-\varrho_i\right),
\end{align}
for all $e_i\in\R^2$.
Summing~\eqref{eq: hlanda inequality} over $i\in\N_N$, we bound
the aggregate supply term using
$\tilde w=\Upsilon_{wy}\tilde y+\eta d$,
$\Upsilon_{wy}\preceq 0$ from Lemma~\ref{lem: interconnection},
and $\varepsilon_i\geq\eta^2/4$. These give
\[
\sum_{i=1}^N
  \bigl(\tilde w_i\tilde y_i-\varepsilon_i\tilde y_i^2\bigr)
\leq \eta d^\top\tilde y-\frac{\eta^2}{4}|\tilde y|^2
= |d|^2-\left|d-\frac{\eta}{2}\tilde y\right|^2
\leq |d|^2.
\]
Together with condition~\eqref{eq: Cond e}, which gives $\frac{\mu_i}{2}e_i^\top Q_ie_i\ge\mu_i\sigma_i\mathcal{B}_i(e_i)$, we obtain
\begin{align}\label{eq: comparison ineq}
\dot{\mathcal{B}}(e(t))\le -\nu\,\mathcal{B}(e(t))+c+|d(t)|^2,
\end{align}
with $\nu$ and $c$ as defined in the statement of Theorem~\ref{the: main}; its consequences for safety and convergence are established in Theorem~\ref{the: practical} below. Consequently, the enforcement of the conditions in \eqref{eq main the conds} yields the comparison inequality~\eqref{eq: comparison ineq} for every admissible parameter realization, which concludes the proof.
\end{proof}

\begin{theorem}[Practical safe stability]\label{the: practical}
Let the conditions of Theorem~\ref{the: main} hold, let $\nu$ and $c$ be as defined in the statement of Theorem~\ref{the: main}, and define the attractor $\mathcal{A}:=\{e\mid \mathcal{B}(e)\le \frac{c}{\nu}\}$. Then, along the trajectories of the error network under the implemented policy~\eqref{eq: policy star}:
(i) for every disturbance with $\|d\|_2^2\le\beta$, $\mathcal{B}(e(t))\le \max\{\mathcal{B}(e(0)),\frac{c}{\nu}\}+\beta$ for all $t\ge0$; in particular, if $e(0)\in\Omega_\alpha$ and $\frac{c}{\nu}\le\alpha$, then $e(t)\in\Omega_{\alpha+\beta}$ for all $t\ge0$;
(ii) if $d\equiv0$, every sublevel set $\Omega_r$ with $r\ge\frac{c}{\nu}$, and in particular $\mathcal{A}$, is invariant;
(iii) for every $d\in\mathcal{L}_2$, $\limsup_{t\to\infty}\mathcal{B}(e(t))\le\frac{c}{\nu}$, \emph{i.e.}, the trajectories converge to the attractor $\mathcal{A}$.
Consequently, if $\frac{c}{\nu}\le\alpha$ and the initial sets satisfy $\mathcal{I}_i\subseteq\Omega_{\gamma_i^{\alpha}\alpha}$ for all $i\in\N_N$, the error network is safely stable in the sense of Definition~\ref{def safe stablity}, with $\mathcal{A}$ the convergence neighborhood.
\end{theorem}
\begin{proof}
(i) Applying the comparison lemma~\cite[Lemma~3.4]{khalil2002nonlinear} to~\eqref{eq: comparison ineq} yields, for all $t\ge0$, $\mathcal{B}(e(t))\le e^{-\nu t}\mathcal{B}(e(0))+\frac{c}{\nu}\left(1-e^{-\nu t}\right)+\int_0^te^{-\nu(t-s)}|d(s)|^2\,\mathrm{d}s$. The first two terms form a convex combination bounded by $\max\{\mathcal{B}(e(0)),\frac{c}{\nu}\}$, and the integral is bounded by $\|d\|_2^2\le\beta$; the particular case follows since $\max\{\alpha,\frac{c}{\nu}\}=\alpha$ when $\frac{c}{\nu}\le\alpha$, where $\mathcal{B}(e(0))\le\alpha$ holds because condition~\eqref{eq:sos_initial} of Lemma~\ref{lem: sos safety} certifies $\mathcal{I}_i\subseteq\Omega_{\gamma_i^{\alpha}\alpha}$, and hence $\mathcal{B}(e(0))=\sum_{i\in\N_N}\mathcal{B}_i(e_i(0))\le\sum_{i\in\N_N}\gamma_i^{\alpha}\alpha=\alpha$ since $\boldsymbol{\gamma}^{\alpha}\in\Gamma$. Moreover, since each storage function is nonnegative, $\mathcal{B}_i(e_i(t))\le\mathcal{B}(e(t))\le\alpha+\beta$, so each subsystem remains in the full-budget sublevel set $\Omega^{i}_{\alpha+\beta}$, outside of which the unsafe set is certified to lie by~\eqref{eq:sos_unsafe}. (ii) For $d\equiv0$ and $\mathcal{B}(e)=r\ge\frac{c}{\nu}$, inequality~\eqref{eq: comparison ineq} gives $\dot{\mathcal{B}}\le-\nu r+c\le0$, so trajectories cannot leave $\Omega_r$~\cite[Section~4.8]{khalil2002nonlinear}. (iii) For $d\in\mathcal{L}_2$ and any $\epsilon>0$, choose $T$ such that $\int_T^{\infty}|d(s)|^2\,\mathrm{d}s\le\epsilon$; applying the bound of part~(i) from time $T$ onward gives $\limsup_{t\to\infty}\mathcal{B}(e(t))\le\frac{c}{\nu}+\epsilon$, and $\epsilon$ is arbitrary. This concludes the proof.
\end{proof}
\begin{corollary}\label{cor: nominal}
If the parameters are known exactly, \emph{i.e.}, $\Delta A^{\kappa}_{(\pi_i,i)}=\Delta L^{\kappa}_{(\pi_i,i)}=0$ for all $\kappa\in\D$ and $\pi_i\in\N_2$, then conditions~\eqref{eq: Cond c} and~\eqref{eq: Cond d} hold with $S_i=0$ and $\varrho_i=0$. Hence $c=0$, the condition $c\le\nu\alpha$ holds trivially, and the attractor reduces to the origin; by Theorem~\ref{the: practical}(iii), $e(t)$ converges to the origin for every $d\in\mathcal{L}_2$, and for $d\equiv0$ the storage function decays exponentially with rate $\nu$, \emph{i.e.}, $\mathcal{B}(e(t))\le e^{-\nu t}\mathcal{B}(e(0))$, implying exponential convergence of the state to the origin. The attractor is therefore the price of parametric uncertainty.
\end{corollary}
The initial-set containment and the unsafe-set exclusion required by Definition~\ref{def safe stablity} can be certified via sum-of-squares (SOS) programming. The satisfaction of the SOS conditions below, along with conditions~\eqref{eq: Cond a}--\eqref{eq: Cond e} and the condition $c\le\nu\alpha$, ensures the safe stability of the error dynamics and their corresponding interconnected network in the sense of
Definition~\ref{def safe stablity}. For fixed $(\mu_i,\sigma_i)$, conditions~\eqref{eq: Cond a}--\eqref{eq: Cond e} and the SOS conditions below are affine in the remaining decision variables $(P_i,Q_i,S_i,\varrho_i,\varepsilon_i)$ and the SOS multipliers, so the synthesis problem is a semidefinite program; if it is infeasible or $c>\nu\alpha$, the synthesis is repeated with revised design parameters. This can be implemented using software tools such as $\mathsf{SOSTOOLS}$~\cite{prajna2005sostools}, in conjunction with semi-definite programming solvers like $\mathsf{CVX}$~\cite{cvx, gb08} and $\mathsf{MOSEK}$~\cite{mosek}. We present the following lemma to illustrate this SOS formulation, which aims to construct the storage function $\mathcal{B}_i(e_i) = \frac{1}{2}e_i^\top P_i e_i$ and the corresponding switching policy $\pi_i$.

\begin{lemma} \label{lem: sos safety}
Consider the storage function \(\mathcal{B}_i(e_i)=\frac{1}{2}e_i^\top P_i e_i\), where \(P_i\succ0\). Let
\(
    \alpha_i := \gamma_i^{\alpha}\alpha,
\)
where \(\boldsymbol{\gamma}^{\alpha}\in\Gamma\). Define the local sublevel sets
\(
    \Omega_{\alpha_i}
    :=
    \{e_i\in\mathbb{R}^{n_i}\mid \mathcal{B}_i(e_i)\le \alpha_i\},
    \)
\(
    \Omega^{i}_{\alpha+\beta}
    :=
    \{e_i\in\mathbb{R}^{n_i}\mid \mathcal{B}_i(e_i)\le \alpha+\beta\}.
\)
Suppose that the initial and unsafe sets are described by
\(
    \mathcal{I}_i
    :=
    \{e_i\in\mathbb{R}^{n_i}\mid w_{i\ell}(e_i)\ge0,\ \ell=1,\ldots,L_i\},
\)
and
\(
    \mathcal{U}_i
    :=
    \{e_i\in\mathbb{R}^{n_i}\mid q_{ij}(e_i)\ge0,\ j=1,\ldots,M_i\},
\)
respectively, where \(w_{i\ell}\) and \(q_{ij}\) are polynomials. If there exist sum-of-squares polynomials \(t_{i\ell}(e_i)\), \(\ell=1,\ldots,L_i\), and \(s_{ij}(e_i)\), \(j=1,\ldots,M_i\), together with a scalar \(\rho_i>0\), such that
\begin{subequations}
\label{eq:sos_conditions}
\begin{align}
    \alpha_i-\mathcal{B}_i(e_i)
    -\sum_{\ell=1}^{L_i}t_{i\ell}(e_i)w_{i\ell}(e_i)
    &\in \Sigma[e_i], \label{eq:sos_initial}\\
    \mathcal{B}_i(e_i)-(\alpha+\beta)-\rho_i
    -\sum_{j=1}^{M_i}s_{ij}(e_i)q_{ij}(e_i)
    &\in \Sigma[e_i], \label{eq:sos_unsafe}
\end{align}
\end{subequations}
then \(\mathcal{I}_i\subseteq\Omega_{\alpha_i}\) and
\(\mathcal{U}_i\subseteq(\Omega^{i}_{\alpha+\beta})^{c}\). Consequently, any trajectory satisfying
\(\mathcal{B}_i(e_i(t))\le\alpha+\beta\) for all \(t\ge0\),
as guaranteed by Theorem~\ref{the: practical}(i) when
$e(0)\in\Omega_\alpha$, $\|d\|_2^2\leq\beta$, and $c\leq\nu\alpha$,
cannot intersect the unsafe set \(\mathcal{U}_i\).
\end{lemma}
\begin{proof}
For any \(e_i\in\mathcal I_i\), one has \(w_{i\ell}(e_i)\geq0\) for all \(\ell=1,\ldots,L_i\). Since each \(t_{i\ell}\) is SOS, the first condition in \eqref{eq:sos_conditions} implies \(\alpha_i-\mathcal{B}_i(e_i)\geq0\), and hence \(e_i\in\Omega_{\alpha_i}\). Therefore, \(\mathcal I_i\subseteq\Omega_{\alpha_i}\). Similarly, for any \(e_i\in\mathcal U_i\), one has \(q_{ij}(e_i)\geq0\) for all \(j=1,\ldots,M_i\). Since each \(s_{ij}\) is SOS, the second condition in \eqref{eq:sos_conditions} implies \(\mathcal{B}_i(e_i)\geq \alpha+\beta+\rho_i\). Thus, \(e_i\notin\Omega^{i}_{\alpha+\beta}\), which gives \(\mathcal U_i\subseteq (\Omega^{i}_{\alpha+\beta})^{c}\). It follows that if \(e_i(t)\in \Omega^{i}_{\alpha+\beta}\) for all \(t\geq0\), then \(e_i(t)\notin\mathcal U_i\) for all \(t\geq0\). Accordingly, the global unsafe set in Definition~\ref{def safe stablity} is taken as $\mathcal{U}:=\bigcup_{i\in\N_N}\{e \mid e_i\in\mathcal{U}_i\}$; the local exclusions then imply $\mathcal{U}\subseteq(\Omega_{\alpha+\beta})^{c}$, since $e_i\in\mathcal{U}_i$ gives $\mathcal{B}(e)\ge\mathcal{B}_i(e_i)>\alpha+\beta$. Together, Theorems~\ref{the: main} and~\ref{the: practical} and Lemma~\ref{lem: sos safety} establish safe stability in the sense of Definition~\ref{def safe stablity}: the conditions~\eqref{eq main the conds} yield the comparison inequality~\eqref{eq: comparison ineq}; Theorem~\ref{the: practical} converts it into the safety envelope $\Omega_{\alpha+\beta}$ and the convergence to $\mathcal{A}$; and Lemma~\ref{lem: sos safety} certifies the initial-set containment and the unsafe-set exclusion.
\end{proof}
Here, we explain how to design the policy \(\pi_i\). After solving the SOS feasibility program in Lemma~\ref{lem: sos safety}, let \(P_i^*\) denote the feasible solution obtained from this program. The corresponding synthesized local switching policy is denoted by \(\pi_i^*\). The next step is to substitute \(P_i^*\) into~\eqref{eq: policy 2} to determine the switching policy \(\pi_i^*\). Both $A_{(\pi_i,i)}$ and $L_{(\pi_i,i)}$ are uncertain in~\eqref{eq: policy 2}; hence, for implementation, the switching rule is evaluated using the nominal matrices $\hat{A}_{(\pi_i,i)}$ and $\hat{L}_{(\pi_i,i)}$, inspired by the works of~\cite{albea2020robust, monir2024lyapunov, monir2026policy}. The proof of Theorem~\ref{the: main} establishes the dissipation inequality directly for this nominal rule, so the implemented policy inherits the guarantees for every admissible parameter realization in the convex hull~\eqref{politopic uncertainity moimdp}, without requiring knowledge of the uncertain parameters. Accordingly, we rewrite~\eqref{eq: policy 2} as
\begin{align} \label{eq: policy star}
    \pi_i(t)^*
    &=
    \arg\min_{\pi_i\in\mathbb{N}_2}
    \underbrace{
    e_i(t)^\top P_i^*
    \left(\hat{A}_{(\pi_i,i)} e_i(t) + \hat{L}_{(\pi_i,i)}\right)
    }_{s_{(\pi_i,i)}(e_i(t))},
\end{align}
where \(s_{(\pi_i,i)}(e_i(t))\) denotes the mode selection criterion associated with mode \(\pi_i\). To determine \(\pi_i^*\),
we introduce the function \(z_i(e_i(t))\) as 
\begin{align} \label{eq func z}
    z_i(e_i(t)) =& s_{(1,i)}(e_i(t)) - s_{(2,i)}(e_i(t)) \nonumber\\
    =& e_i(t)^\top P_i^* ( \hat{A}_{{(1,i)}} - \hat{A}_{{(2,i)}}) e_i(t) \nonumber\\
    &+ e_i(t)^\top P_i^* (\hat{L}_{{(1,i)}}-\hat{L}_{{(2,i)}}).
\end{align}
Since \(\pi_i\in\mathbb{N}_2\), this function compares the two mode selection criteria and determines the active switching mode. For DGUs implemented by buck converters, \( z_i(e_i(t)) \) in~\eqref{eq func z} can be simplified to the form
\begin{align}
\label{eq func z buck}
    z_i^{\text{buck}}(e_i(t)) =  e_i(t)^\top P_i^* (\hat{L}_{{(1,i)}}-\hat{L}_{{(2,i)}}).
\end{align}
Similarly, for DGUs implemented by boost converters, \( z_i(e_i(t)) \) takes the form
\begin{align}
\label{eq func z boost}
    z_i^{\text{boost}}(e_i(t))
    =&
    e_i(t)^\top P_i^*
    \left(\hat{A}_{(1,i)}-\hat{A}_{(2,i)}\right)e_i(t)\nonumber\\
    &+
    e_i(t)^\top P_i^*
    \left(\hat{L}_{(1,i)}-\hat{L}_{(2,i)}\right).
\end{align}
By using the function \( z_i(e_i(t)) \), we can identify the policy \( \pi_i^* \) that minimizes the mode selection criterion \( s_{(\pi_i,i)}(e_i(t)) \). We then define the following rule to select \(\pi_i \in \mathbb{N}_2\) for each subsystem:
\begin{align} \label{eq policy rule}
  \pi_i^* = \begin{cases}
        1, &\text{if } z_i(e_i(t))\le0,\\
        2, &\text{if } z_i(e_i(t))>0.
    \end{cases}
\end{align}
The rule above, together with Theorem~\ref{the: main} and Lemma~\ref{lem: sos safety}, allows us to design a robust switching policy for each DGU locally while ensuring the safe stability property for the DC microgrid. The steps of this approach are summarized in Algorithm~\ref{alg}.

\begin{algorithm}[t]
\SetKwInOut{Input}{Input}
\SetKwInOut{Output}{Output}
\caption{Decentralized Robust Safe Switching Policy Synthesis for DC Microgrids}
\label{alg}

\Input{DGU models with nominal parameters and uncertainty intervals,
network graph $\mathcal{G}(\mathcal{V},\mathcal{E})$ with line
resistances $R_{ij}$, voltage references $V_i^d$, initial sets
$\mathcal{I}_i$ and unsafe sets $\mathcal{U}_i$ in error coordinates,
disturbance gain $\eta$, and energy budget $\beta$.}

\Output{Local switching policies $\pi_i^*$, certified safety level
$\alpha+\beta$, and ultimate storage level $c/\nu$.}

\BlankLine
\textbf{1. Compute the operating points and error models}\;
\ForEach{$i\in\N_N$}{
    Compute the nominal line current $\bar{w}_i$ using \eqref{eq:nominal_current}\;
    Solve~\eqref{eq. operating points} for $\bar{I}_{t_i}$ and
    $\lambda\in\Lambda_2$ with
    $\bar{x}_i=[V_i^d;\bar{I}_{t_i}]$ satisfying
    Assumption~\ref{ass: operating point}\;
    Form the nominal error model~\eqref{eq. error dy} and evaluate
    the uncertain matrices at the vertices
    in~\eqref{politopic uncertainity moimdp}\;
}

\BlankLine
\textbf{2. Compute the local certificates}\;
Choose $\alpha\geq 0$ and $\boldsymbol{\gamma}^{\alpha}\in\Gamma$.
For each $i\in\N_N$, set $\alpha_i=\gamma_i^{\alpha}\alpha$
and choose $0<\mu_i<1$ and $\sigma_i>0$\;
\ForEach{$i\in\N_N$}{
    Minimize $\varrho_i$ subject to
    \eqref{eq: Cond a}--\eqref{eq: Cond e},
    $\varepsilon_i\geq\eta^2/4$, and the set-containment
    conditions~\eqref{eq:sos_conditions} with initial level
    $\alpha_i$ and safety level $\alpha+\beta$\;
    If feasible, retain $P_i^*$ and $\varrho_i$.
    Otherwise, report that the chosen design parameters yield
    no certificate\;
}

\BlankLine
\textbf{3. Check the network certificate and construct the policies}\;
Compute $\displaystyle \nu=\min_{i\in\N_N}\mu_i\sigma_i$
and $\displaystyle c=\frac{1}{2}\sum_{i\in\N_N}\mu_i\varrho_i$\;
\If{$c>\nu\alpha$}{
    Revise the design parameters and repeat Step~2\;
}
\ForEach{$i\in\N_N$}{
    Form $z_i$ from $P_i^*$ and the nominal error model
    using~\eqref{eq func z}. At run time, apply the switching
    rule~\eqref{eq policy rule} with $e_i=x_i-\bar{x}_i$\;
}
\end{algorithm}

\begin{remark}
The uncertainty description is not restricted to fixed parameter realizations. Let $R_i(\cdot)$ and $R_{t_i}(\cdot)$ be measurable parameter trajectories satisfying $R_i(t)\in[\underbar{R}_i,\overbar{R}_i]$ and $R_{t_i}(t)\in[\underbar{R}_{t_i},\overbar{R}_{t_i}]$ for all $t\ge0$; equivalently, $\theta_i(t):=[\frac{1}{R_i(t)};R_{t_i}(t)]\in\Theta_i:=[\frac{1}{\overbar{R}_i},\frac{1}{\underbar{R}_i}]\times[\underbar{R}_{t_i},\overbar{R}_{t_i}]$. Since the pair $[A_{(\pi_i,i)}(t),L_{(\pi_i,i)}(t)]$ depends affinely on $\theta_i(t)$, it remains in the convex hull~\eqref{politopic uncertainity moimdp} at every time, with the operating points $\bar{x}_i$ and the nominal matrices still computed from the nominal values $(\hat{R}_{t_i},\hat{R}_i)$. Hence the vertex-wise inequalities of Theorem~\ref{the: main}, which hold throughout this hull with the common storage matrices $P_i$, remain valid pointwise along any such parameter trajectory, and the guarantees of Theorems~\ref{the: main} and~\ref{the: practical} are preserved. Since the storage matrices $P_i$ are constant, no bounds on the rates of parameter variation are required.
\end{remark}

\section{Case Studies}
\label{sec cs}

\begin{figure}
	\centering
	\includegraphics[width=0.7\linewidth]{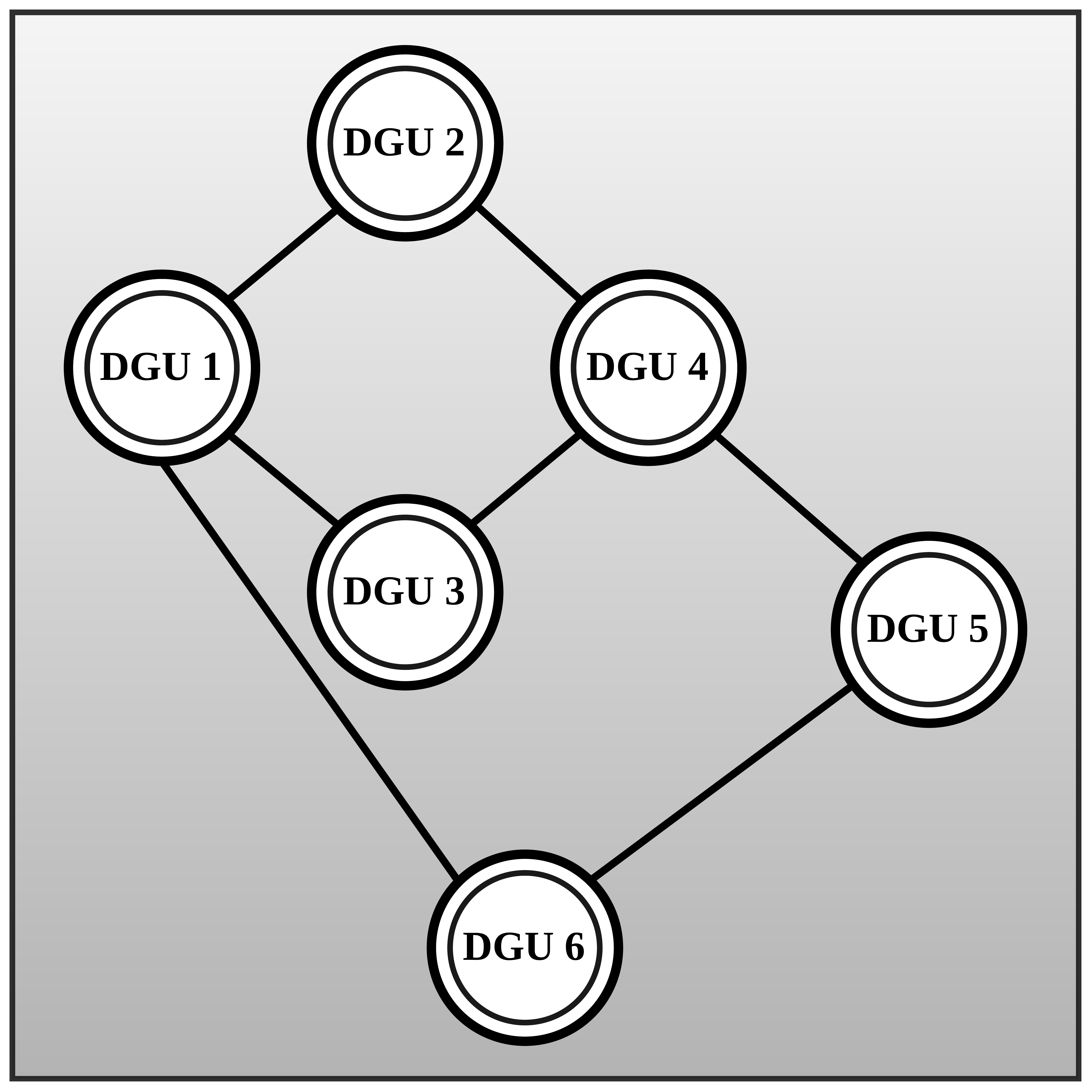}
	\caption{Representation of the DC microgrid composed of six DGUs. The connecting power lines are represented by the edges.}
	\label{fig:csConnection}
\end{figure}

We apply Algorithm~\ref{alg} to the six-DGU DC microgrid shown in
Fig.~\ref{fig:csConnection}. The meshed topology is adopted from
\cite{nahata2020passivity,tucci2017line}, and the line resistances
are given in Table~\ref{tab:line_resistances}. We consider three
converter configurations: six buck converters, six boost converters,
and a mixed configuration with buck converters at DGUs~1, 2, and~4
and boost converters at DGUs~3, 5, and~6.

All three configurations use the voltage references
$V^d=[47.95,48.00,47.90,47.85,47.90,47.80]^\top$.
For each DGU, the uncertainty intervals for the parasitic resistance
$R_{t_i}$ and load resistance $R_i$ are $\pm2\%$ and $\pm1\%$
of their respective nominal values. The local initial set is
$\mathcal{I}_i=[-0.85,0.85]^2$ in voltage and current error
coordinates, with voltage measured in volts and current in amperes.
The safety requirement is $|e_{V_i}(t)|<4.7$ for every DGU and
all $t\geq0$. The disturbance enters through
$\Upsilon_{wd}=\eta I_6$, with $\eta=0.2$, and satisfies the
network-wide energy bound $\|d\|_2^2\leq\beta=0.0084$.

\begin{table}[t]
	\centering
	\caption{Power-Line Resistances Used in All Case Studies}
	\label{tab:line_resistances}
	\scriptsize
	\setlength{\tabcolsep}{3.4pt}
	\renewcommand{\arraystretch}{1.18}
	\begin{tabular}{c|ccccccc}
		\hline
		\textbf{Power line} 
		& \textbf{$R_{12}$} 
		& \textbf{$R_{13}$} 
		& \textbf{$R_{34}$} 
		& \textbf{$R_{24}$} 
		& \textbf{$R_{45}$} 
		& \textbf{$R_{16}$} 
		& \textbf{$R_{56}$} \\
		\textbf{Unit}
		& \(\Omega\)
		& \(\Omega\)
		& \(\Omega\)
		& \(\Omega\)
		& \(\Omega\)
		& \(\Omega\)
		& \(\Omega\) \\
		\hline
		\textbf{Value} 
		& 0.05 
		& 0.07 
		& 0.06 
		& 0.04 
		& 0.08 
		& 0.10 
		& 0.08 \\
		\hline
	\end{tabular}
\end{table}

\subsection{Case Study 1: Microgrid with Six Buck Converters}

Table~\ref{tab:buck_parameters} gives the nominal electrical parameters
of the six buck converters. 
Using the prescribed voltage references and the line resistances in
Table~\ref{tab:line_resistances}, we compute the line currents
$\bar w_i$ and solve~\eqref{eq. operating points} with the buck
matrices in~\eqref{eq: sas buck} for the equilibrium currents
$\bar I_{t_i}$ and nominal duty ratios $\lambda_{1,i}$.
The resulting operating points are $\bar{x}_i=[V_i^d;\bar{I}_{t_i}]$,
with converter currents
\[
    [\bar{I}_{t_1},\ldots,\bar{I}_{t_6}]
    = [6.0,\,9.6,\,2.5,\,18.7,\,13.9,\,3.2].
\]
The corresponding nominal duty ratios are
$$[\lambda_{1,1},\ldots,\lambda_{1,6}]= [0.492,\,0.509,\,0.482,\,0.572,\,0.534,\,0.497].$$

\begin{table}[t]
    \centering
    \caption{Nominal Electrical Parameters of the Buck Converter DGUs}
    \label{tab:buck_parameters}
    \scriptsize
    \setlength{\tabcolsep}{3.4pt}
    \renewcommand{\arraystretch}{1.18}
    \begin{tabular}{c|ccccc}
        \hline
        \textbf{DGU} & $R_{t_i}^{\rm nom}$ & $L_{t_i}$ & $C_{t_i}$
                     & $R_i^{\rm nom}$ & $V_{dc,i}$ \\
                     & ($\Omega$) & (mH) & (mF) & ($\Omega$) & (V) \\
        \hline
        1 & 0.2 & 1.8 & 2.2 & 10 & 100 \\
        2 & 0.3 & 2.0 & 1.9 & 10 & 100 \\
        3 & 0.1 & 2.2 & 1.7 & 20 & 100 \\
        4 & 0.5 & 3.0 & 2.5 &  2 & 100 \\
        5 & 0.4 & 1.2 & 2.0 &  4 & 100 \\
        6 & 0.6 & 2.5 & 3.0 &  8 & 100 \\
        \hline
    \end{tabular}
\end{table}

For the local certificates, we choose
$P_i=\mathsf{diag}(C_{t_i},L_{t_i})$,
$\varepsilon_i=\eta^2/4=0.01$, $\mu_i=0.5$, and $\sigma_i=45$.
We set $\alpha=0.0101$ and allocate it among the DGUs in proportion
to $C_{t_i}+L_{t_i}$. This allocation satisfies the initial-set
condition of Lemma~\ref{lem: sos safety}, since
\[
    \max_{e_i\in\mathcal I_i}\mathcal B_i(e_i)
    =\tfrac12(C_{t_i}+L_{t_i})(0.85)^2\leq\alpha_i.
\]
With this choice of $P_i$, the buck switching score
in~\eqref{eq func z buck} reduces to $z_i(e_i)=V_{dc,i}e_{I_i}$,
where $e_{I_i}=I_{t_i}-\bar I_{t_i}$. Thus, the local policy selects
mode~1 when $I_{t_i}\leq\bar I_{t_i}$ and mode~2 otherwise.
The local synthesis conditions give $\nu=22.5$ and $c = 0.206$,
so that $c/\nu = 0.0092<\alpha$. By
Theorem~\ref{the: practical}, the network storage remains at most $\alpha+\beta=0.0185$. To verify voltage safety, the
smallest local storage compatible with an unsafe voltage error is
\[
    \min_{i\in\mathbb N_N}\;
    \min_{|e_{V_i}|\geq4.7}\mathcal B_i(e_i)
    =\min_{i\in\mathbb N_N}\tfrac12 C_{t_i}(4.7)^2
    =0.0187765.
\]
Since this value exceeds the certified network level, every DGU
satisfies $|e_{V_i}(t)|<4.7$ for all $t\geq0$.

\begin{figure}[t]
    \centering
    \includegraphics[width=\linewidth]{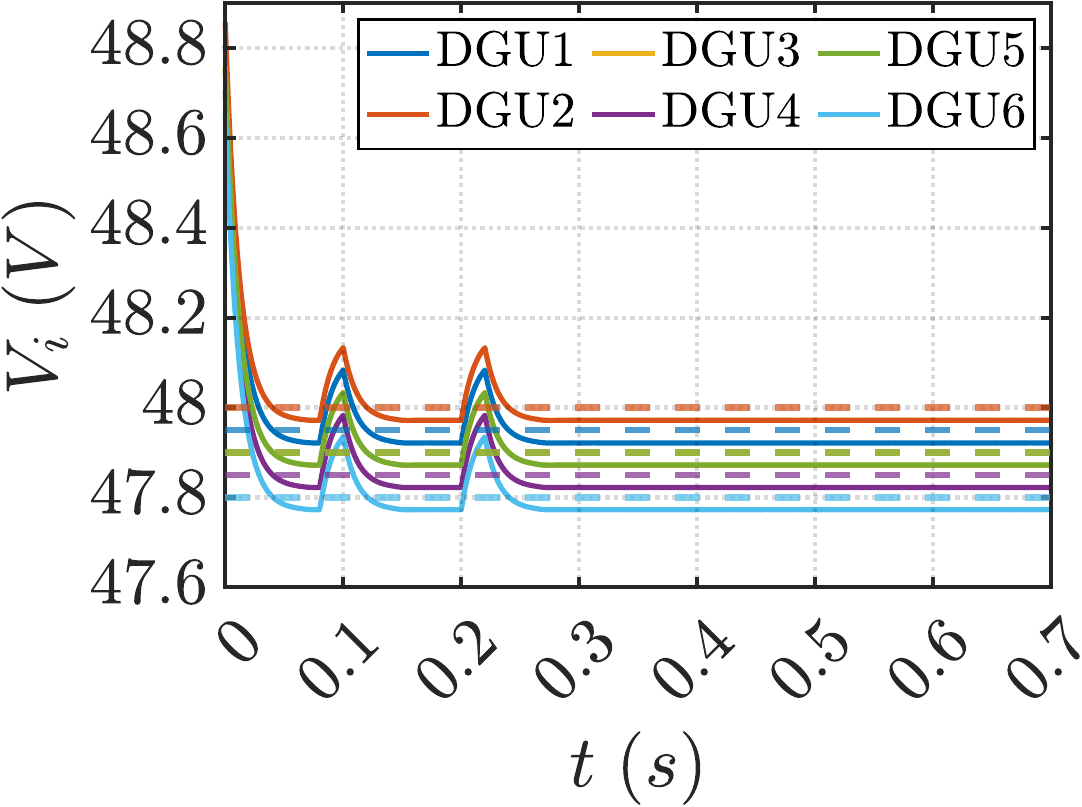}
    \caption{Safe voltage regulation performance of the microgrid with six buck converters. DGU voltage trajectories with dashed horizontal lines denoting the desired voltage values under the admissible disturbance applied at $t=0.08$~s and $t=0.2$~s.}
	\label{fig:buck_voltage_response}
\end{figure}

Fig.~\ref{fig:buck_voltage_response} shows the response when the
disturbance is applied at $t=0.08$~s and $t=0.2$~s. After each
disturbance, the six voltages return close to their references.

\subsection{Case Study 2: Microgrid with Six Boost Converters}

Table~\ref{tab:boost_parameters} gives the nominal parameters of
the six boost converters. For DGU~4, the load resistance is
increased from $2~\Omega$ to $4~\Omega$ so that the prescribed
voltage reference is attainable with a $40$~V input. Solving
\eqref{eq. operating points} with the boost matrices
in~\eqref{eq: sas boost} and selecting the larger root for
$\lambda_{2,i}$ gives the equilibrium currents and mode weights
\begin{align*}
[\bar I_{t_1},\ldots,\bar I_{t_6}] & =  [10.3,\,17.1,\,4.4,\,9.1,\,21.0,\,4.1],\\
[\lambda_{2,1},\ldots,\lambda_{2,6}] & = [0.583,\,0.560,\,0.575,\,0.741,\,0.660,\,0.785].
\end{align*}

\begin{table}[t]
    \centering
    \caption{Nominal Electrical Parameters of the Boost Converter DGUs}
    \label{tab:boost_parameters}
    \scriptsize
    \setlength{\tabcolsep}{3.4pt}
    \renewcommand{\arraystretch}{1.18}
    \begin{tabular}{c|ccccc}
        \hline
        \textbf{DGU} & $R_{t_i}^{\rm nom}$ & $L_{t_i}$ & $C_{t_i}$
                     & $R_i^{\rm nom}$ & $V_{dc,i}$ \\
                     & ($\Omega$) & (mH) & (mF) & ($\Omega$) & (V) \\
        \hline
        1 & 0.2 & 1.8 & 2.2 & 10 & 30 \\
        2 & 0.3 & 2.0 & 1.9 & 10 & 32 \\
        3 & 0.1 & 2.2 & 1.7 & 20 & 28 \\
        4 & 0.5 & 3.0 & 2.5 &  4 & 40 \\
        5 & 0.4 & 1.2 & 2.0 &  4 & 40 \\
        6 & 0.6 & 2.5 & 3.0 &  8 & 40 \\
        \hline
    \end{tabular}
\end{table}

We use the same storage matrices and design parameters as in
Case Study~1. With $P_i=\mathsf{diag}(C_{t_i},L_{t_i})$, the matrix
$P_i(\hat A_{(1,i)}-\hat A_{(2,i)})$ is skew-symmetric, so the
quadratic term in~\eqref{eq func z boost} vanishes. The local
switching score reduces to
\[
    z_i(e_i)=V_i^d\,e_{I_i}-\bar I_{t_i}\,e_{V_i},
\]
and the policy selects mode~1 when $z_i(e_i)\leq0$ and mode~2
otherwise.

\begin{figure}[t]
    \centering
    \includegraphics[width=\linewidth]{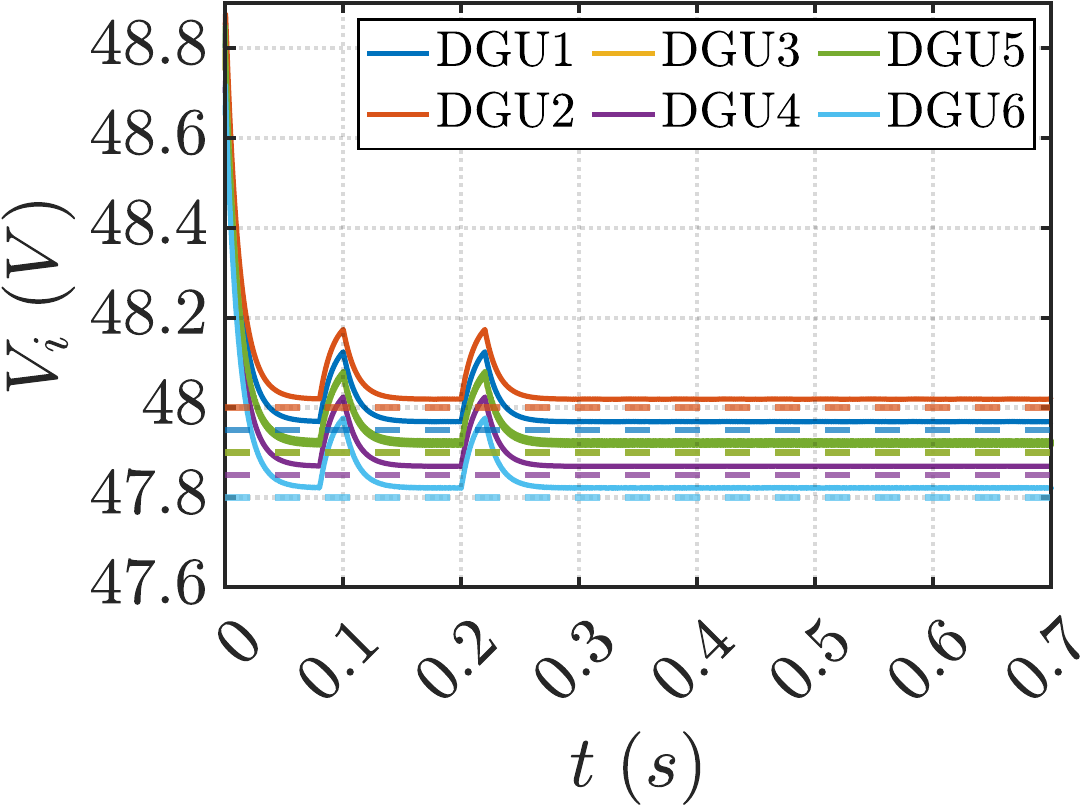}
    \caption{Safe voltage regulation performance of the microgrid with six boost converters. DGU voltage trajectories with dashed horizontal lines denoting the desired voltage values under the admissible disturbance applied at $t=0.08$~s and $t=0.2$~s.}
	\label{fig:boost_voltage_response}
\end{figure}

The local certificates give $c = 0.186$ and $\nu=22.5$, hence
$c/\nu = 0.0083<\alpha=0.0101$. The certified storage level is
therefore $\alpha+\beta=0.0185$. Since the storage matrices and
voltage-error limit are the same as in Case Study~1, the same
unsafe-set exclusion establishes $|e_{V_i}(t)|<4.7$ for all
six DGUs. Fig.~\ref{fig:boost_voltage_response} shows the voltage
response to the two disturbance events.

\subsection{Case Study 3: Microgrid with Mixed Buck and Boost Converters}

DGUs~1, 2, and~4 use the buck converters of
Table~\ref{tab:buck_parameters}, and DGUs~3, 5, and~6 use the boost
converters of Table~\ref{tab:boost_parameters}. Since the voltage
references and line resistances are unchanged, each DGU has the same
nominal line current $\bar w_i$ as in the corresponding homogeneous
case. Its operating point and local switching policy therefore carry
over directly.

Combining the local certificates for these six converters gives
$c = 0.229$ and $\nu=22.5$. The resulting ultimate storage level
$c/\nu = 0.0102$ exceeds the initial-storage bound
$\alpha=0.0101$ used in the two homogeneous cases. We increase the
allocation for DGU~4 to $\alpha_4=0.0023$, which gives
$\alpha=0.0103$ and satisfies $c/\nu\leq\alpha$. With the same
disturbance budget $\beta=0.0084$, the certified storage level is
$\alpha+\beta=0.0187$. This remains below the minimum storage
$0.0187765$ on the unsafe voltage boundary computed in Case Study~1.
Hence $|e_{V_i}(t)|<4.7$ for every DGU and all $t\geq0$.

\begin{figure}[t]
    \centering
    \includegraphics[width=\linewidth]{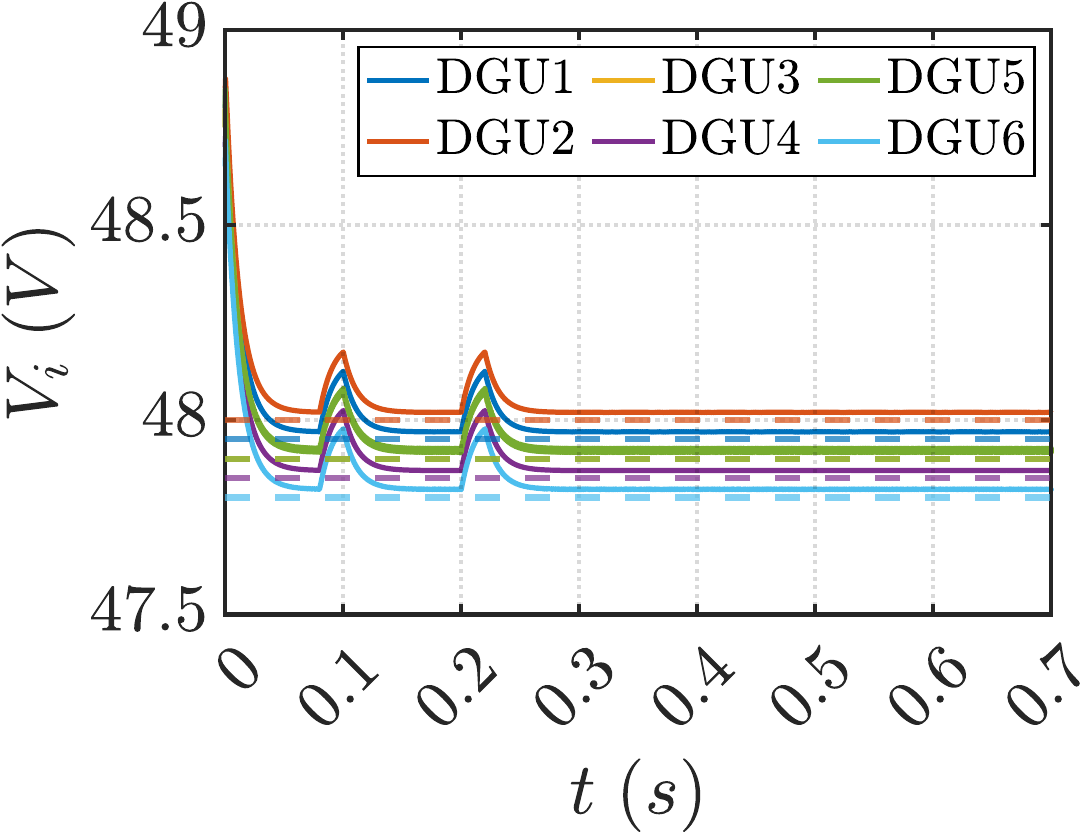}
    \caption{Safe voltage regulation performance of the heterogeneous buck--boost microgrid. DGU voltage trajectories with dashed horizontal lines denoting the desired voltage values under the admissible disturbance applied at $t=0.08$~s and $t=0.2$~s.}
	\label{fig:mixed_voltage_response}
\end{figure}

\begin{figure}[t]
    \centering
    \includegraphics[width=0.8\linewidth]{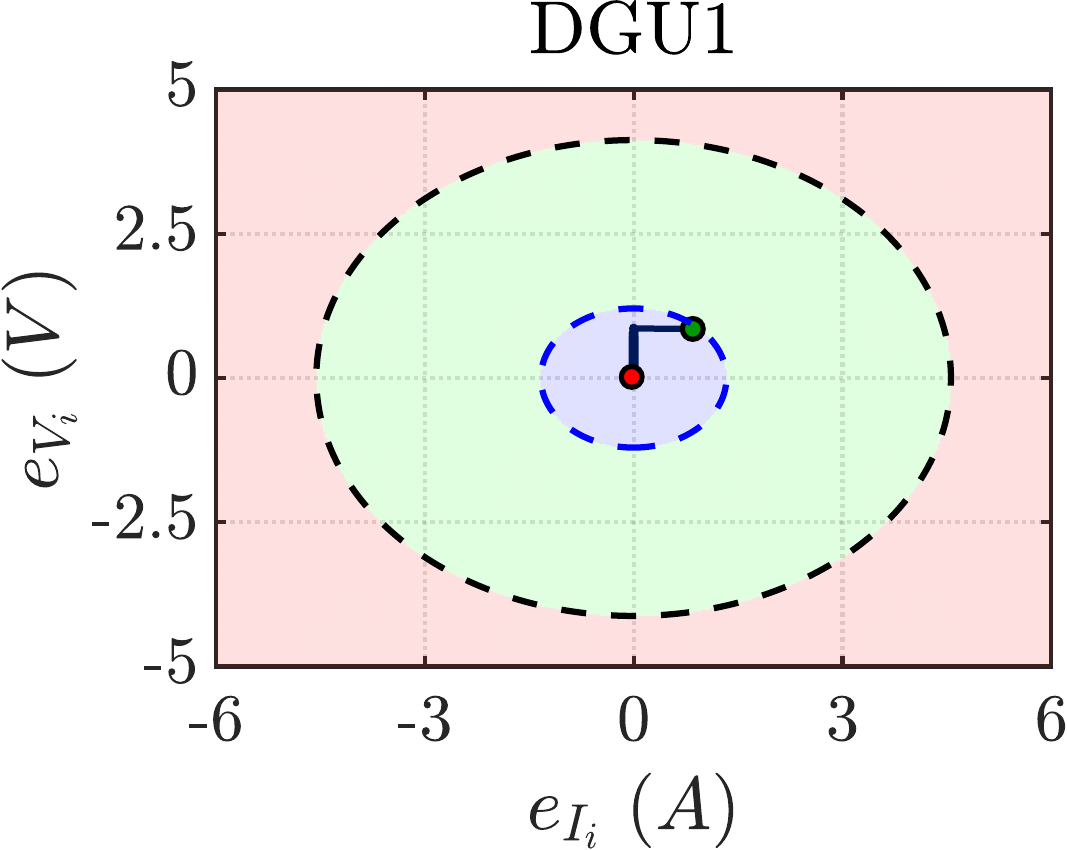}
    \\[2mm]
    \includegraphics[width=0.8\linewidth]{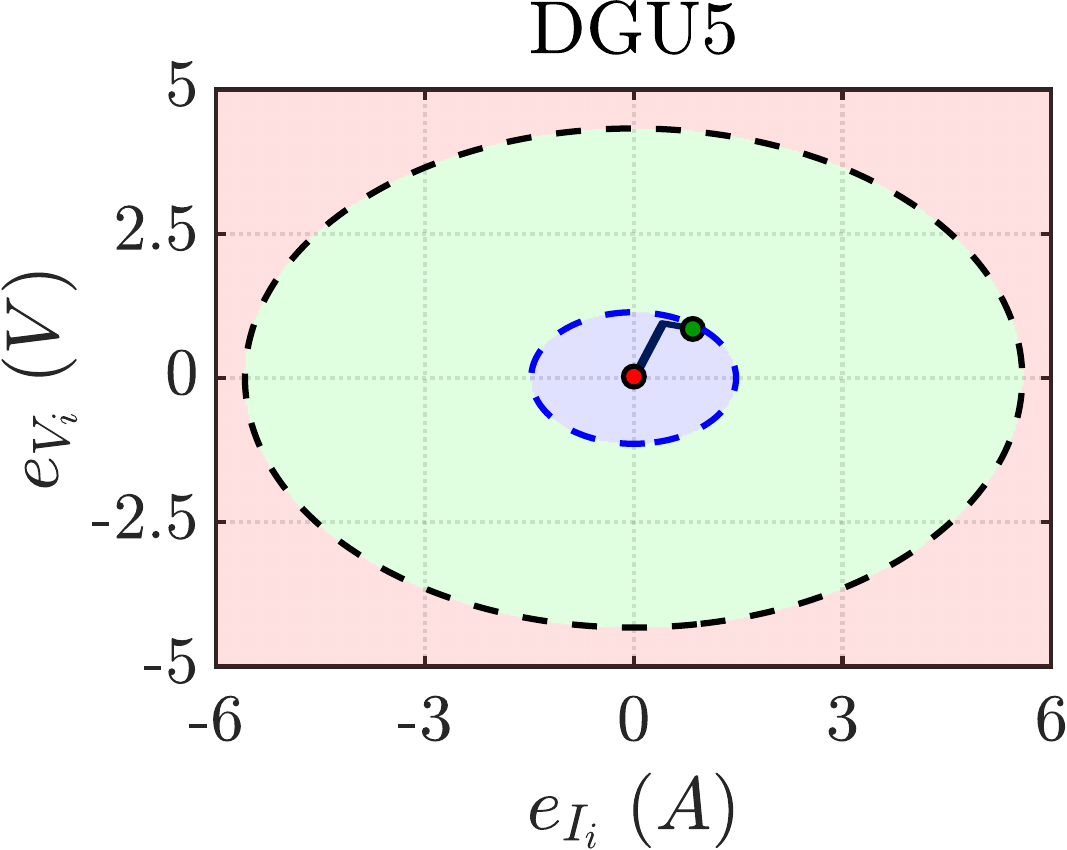}
    \caption{Representative error-state trajectories for DGU~1 (buck, top) and DGU~5 (boost, bottom) in the heterogeneous buck--boost microgrid. The inner blue region denotes the initial set $\Omega_{\alpha_i}$, and the green region denotes the certified safe set $\Omega^{i}_{\alpha+\beta}$, contained in the admissible voltage-error strip $|e_{V_i}|\le 4.7$. The navy curves show the error trajectories in the $(e_{I_i},e_{V_i})$ plane; green and red markers denote the initial and final points. Both trajectories remain within their certified safe sets under the admissible disturbance.}
	\label{fig:mixed_safety}
\end{figure}

Fig.~\ref{fig:mixed_voltage_response} shows the voltage responses
of all six DGUs. Fig.~\ref{fig:mixed_safety} illustrates the
certificate in the error-state plane for one buck converter and one
boost converter. Both trajectories remain inside their respective
storage sublevel sets during the disturbance events.

\section{Conclusion} \label{sec conc}

This paper presented a decentralized method for safe voltage regulation
in DC microgrids with uncertain buck and boost converters. Each DGU
selects its switching mode using its local state and nominal converter
model. By combining local storage functions, we obtained a network
certificate that bounds transient voltage deviations and establishes
convergence to a neighborhood of the desired operating point under
parametric uncertainty and finite-energy interconnection disturbances.
Across the three six-DGU configurations, the certificate guarantees
that every voltage error remains below a certain threshold for the
prescribed initial sets and disturbance budget. The mixed configuration
also illustrates how local switching policies can be reused when
converter types are combined, with the network certificate recomputed
for the resulting configuration.

Future work will consider data-driven synthesis of local switching
policies when the mode dynamics are unknown. Extending the load model
to include constant-power loads would allow the analysis to account
for their negative incremental impedance. A further direction is to
synthesize switching policies for richer temporal-logic requirements beyond
voltage safety analogous to
the frequency-recovery requirements considered
in~\cite{wooding2020frequency, monir2025logic}.

\bibliographystyle{IEEEtran}
\bibliography{ref}

\begin{IEEEbiography}[{\includegraphics[width=1in,height=1.25in,clip,keepaspectratio]{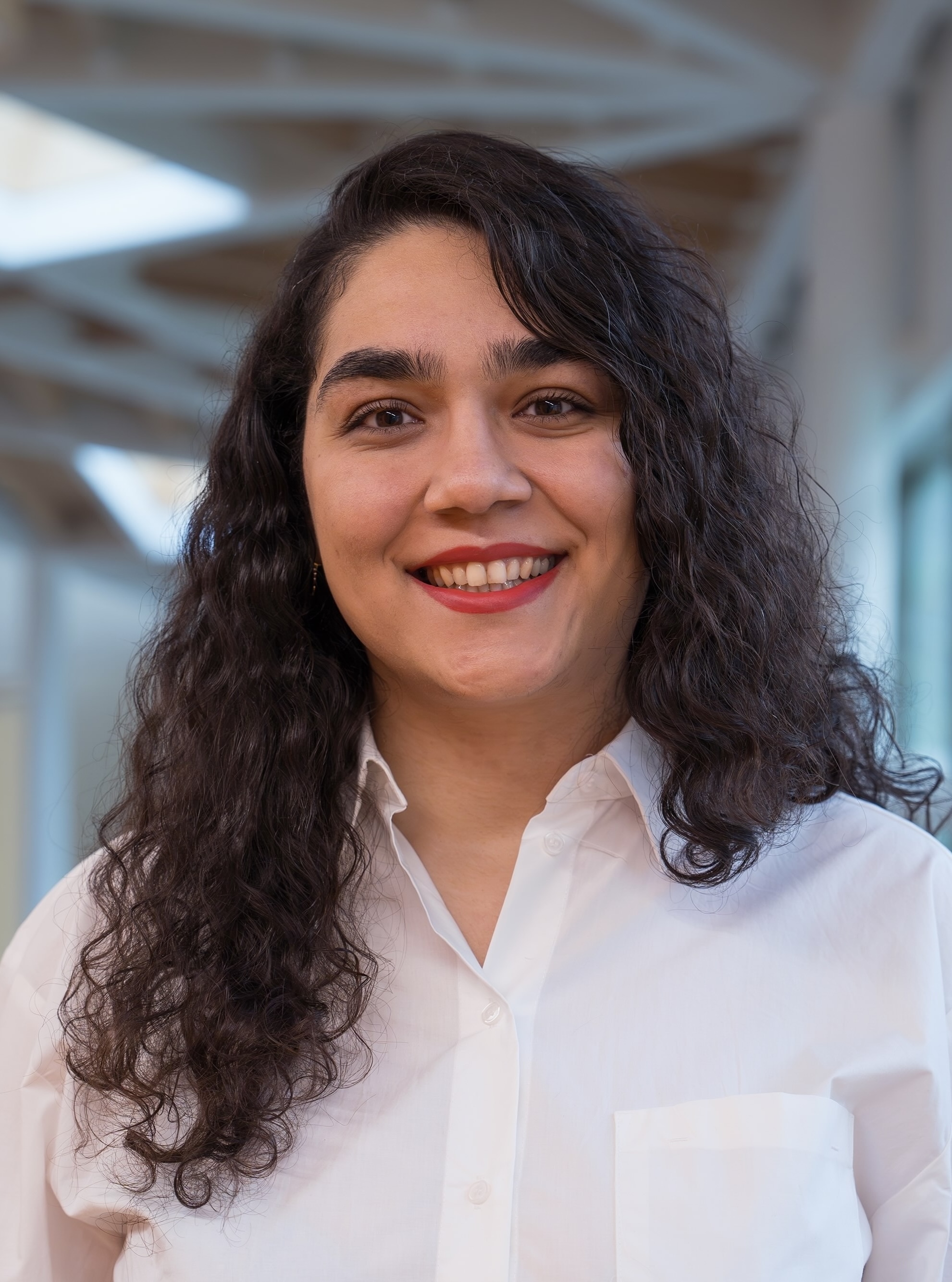}}]{Negar Monir}
(Student Member, IEEE) received the B.Sc. degree in Electrical Engineering (Control) from the University of Tabriz, Tabriz, Iran, in 2015, and the M.Sc. degree in Electrical Engineering (Control) from Amirkabir University of Technology (Tehran Polytechnic), Tehran, Iran, in 2020. She is currently pursuing the Ph.D. degree in Computer Science with the School of Computing, Newcastle University, Newcastle upon Tyne, U.K., supported by the EPSRC Postgraduate Research Studentship. Her research focuses on developing formal methods for the analysis and design of cyber--physical systems (CPS) operating under uncertainty. Her research interests include formal verification and synthesis of CPS, compositional analysis of interconnected systems, uncertainty-aware resilience analysis, optimization and decision-making under uncertainty, data-driven synthesis of complex systems, and applications in power and energy systems.
\end{IEEEbiography}

\begin{IEEEbiography} [{\includegraphics[width=1in,height=1.25in,clip,keepaspectratio]{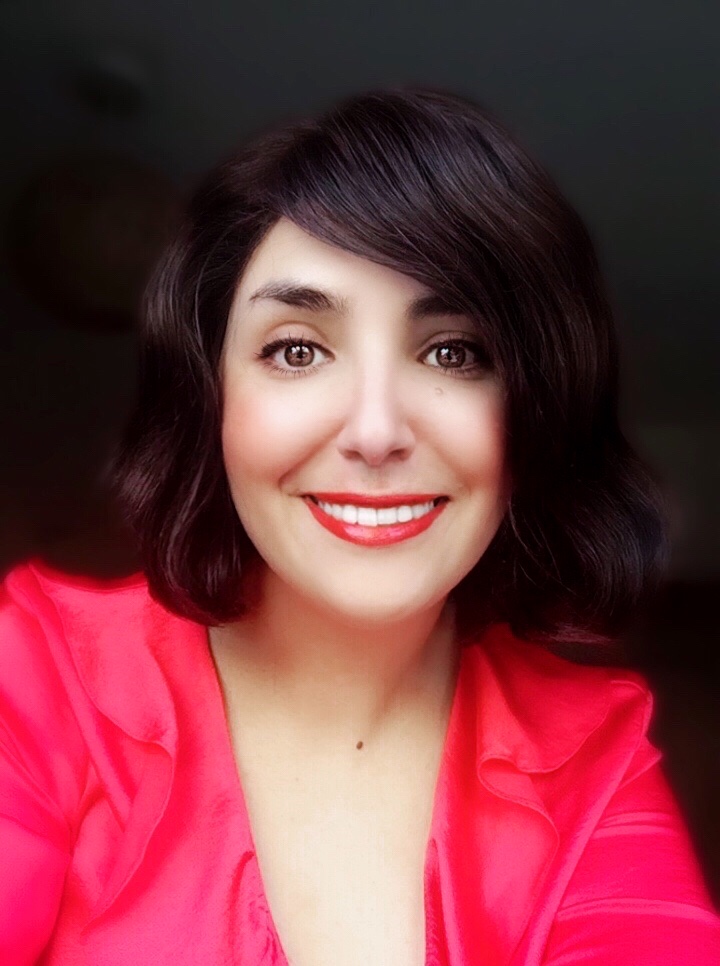}}]
{Mahdieh S. Sadabadi} (Senior Member, IEEE) is currently an Assistant Professor in the Department of Electrical and Electronic Engineering, The University of Manchester, UK. Previously, she held academic positions at Queen Mary University of London and the University of Sheffield. She was a Postdoctoral Research Associate at the University of Cambridge and a Postdoctoral Fellow at Linköping University in Sweden. She received her PhD from the Swiss Federal Institute of Technology in Lausanne (EPFL), Switzerland, in 2016. She is a recipient of the Alexander von Humboldt Research Fellowship. She held visiting positions at École Polytechnique de Montréal (Montreal, QC, Canada), LAAS-CNRS (Toulouse, France), KTH Royal Institute of Technology (Stockholm, Sweden), and Kiel University (Kiel, Germany). Her research interests are generally centered on stability and control of converter-dominant power grids.
\end{IEEEbiography}

\begin{IEEEbiography}[{\includegraphics[width=1in,height=1.25in,clip,keepaspectratio]{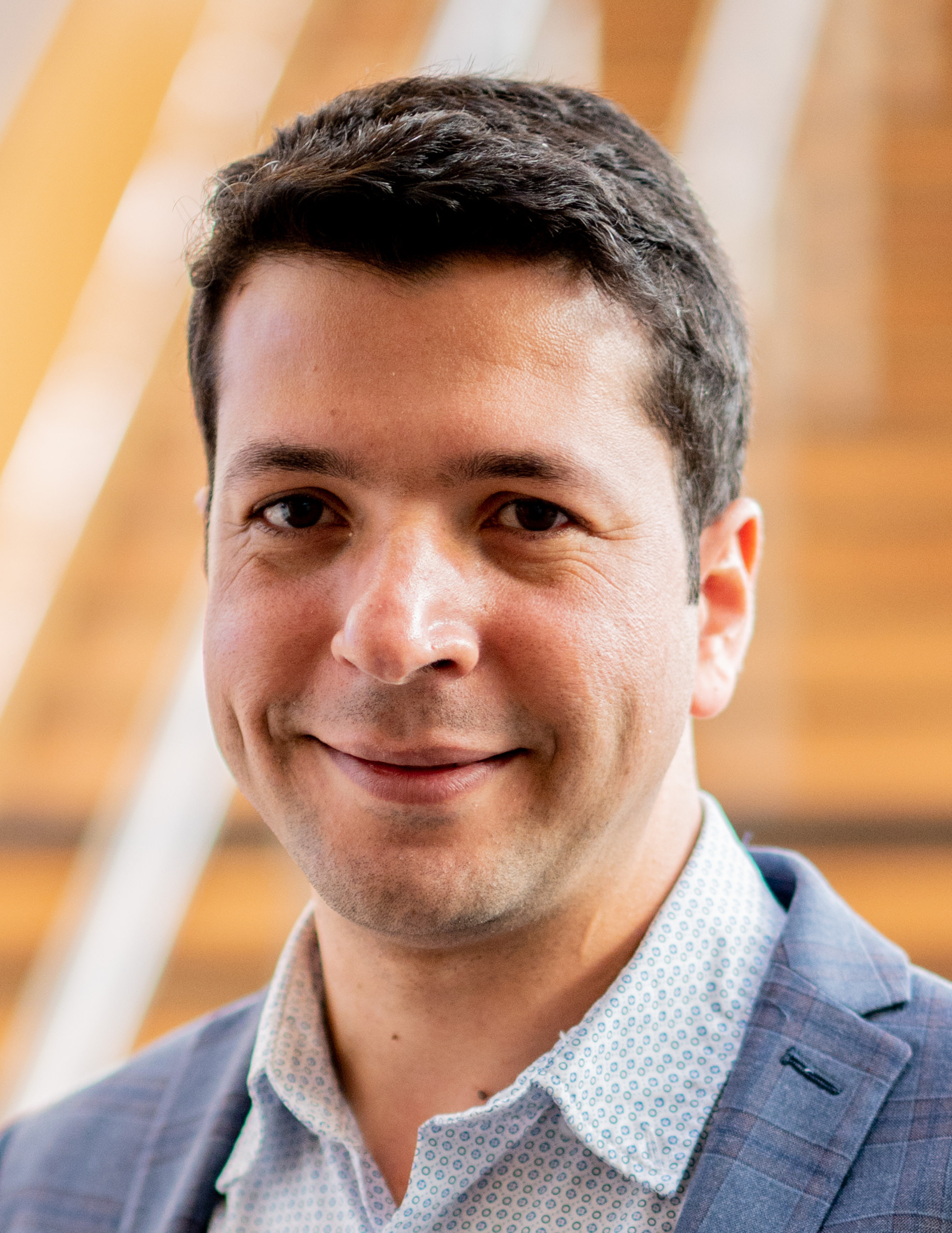}}]{Sadegh Soudjani} is Full Professor and Chair in Cyber-Physical Systems, and Director of Global Engagement at the University of Birmingham, United Kingdom. He is also a Senior Research Group Leader at the Max Planck Institute for Software Systems, Germany. Previously, he had appointments at Oxford University and Newcastle University. He got his PhD from the Delft Centre for Systems and Control, TU Delft, the Netherlands. Sadegh's research addresses Safe Autonomy and AI challenges using symbolic and formal techniques with the goal of developing an integrated environment for programming, verifying, and designing high-performance cyber-physical systems perceiving and acting in the uncertain physical world. He is the recipient of an ERC Consolidator Grant, coordinated the SymAware Project and is the PI for SWIFT-BUILD project funded by the European Innovation Council. He has also received the EPSRC New Investigator Award, Newcastle Teaching Award, the Best Paper Award from QEST, and the DISC Best PhD Thesis Award.
\end{IEEEbiography}

\end{document}